\documentclass[pdflatex,sn-apa]{sn-jnl}

\usepackage{amsthm,amsfonts,amsmath,amssymb,stmaryrd}
\usepackage{hyperref,graphicx,tikz}
\usepackage{mathtools}
\usepackage{booktabs}
\usepackage{colortbl}
\definecolor{bpalGreen}{HTML}{EEF5D8}
\newcommand{\bpalref}[2]{\hyperref[#2]{\mathrm{#1}\ref*{#2}}}
\usepackage{xurl}

\usepackage{enumitem}
\usepackage{float}
\setlist[enumerate]{label=(\arabic*),ref=\arabic*}
\usetikzlibrary{arrows.meta, positioning,calc,decorations.pathreplacing,shapes.geometric}
\theoremstyle{thmstylethree}
\newtheorem{definition}{Definition}

\theoremstyle{thmstyleone}

\newtheorem{lemma}[definition]{Lemma}
\newtheorem{theorem}[definition]{Theorem}

\newtheorem*{claim*}{Claim}

\theoremstyle{thmstyletwo}
\newtheorem{remark}[definition]{Remark}

\title{Stabilization and Convergence of Models, Truth, and Knowledge under Iterated Public Announcements}
\date{\today}
\author*[1]{\fnm{Eiji} \sur{Yamada}}\email{yamada.e.112d@m.isct.ac.jp}
\affil*[1]{\orgdiv{Department of Mathematical and Computing Science}, \orgname{Institute of Science Tokyo}, \state{Tokyo}, \country{Japan}}

\abstract{We ask what it means to publicly announce the same information repeatedly to a group of agents in terms of stabilization and convergence. We first define several notions of stabilization and convergence of models, pointed models, and truth of formulas under iterated announcements of $\varphi$. We then analyze their logical relationships for all possible combinations of at most one fixed object, a converging object, and a quantifier order. In particular, we show that truth stabilization of every formula at every state of every model is equivalent to finite stabilization of every model, whose stabilization stage can be taken uniformly. We also analyze stabilization and convergence of knowledge, belief, and possibility, as well as knowing whether and ignorance. We show that stabilization of these notions over all pointed models is equivalent to that of truth over all pointed models. This is also equivalent to requiring that, in every pointed model, belief remain consistent at stage $\omega$ whenever belief remains consistent at every finite stage. Finally, we investigate the acquisition and loss of knowledge, belief, and possibility, showing that these can follow any prescribed infinite binary sequence.}


\begin{document}

\maketitle

\section{Introduction}\label{sec:introduction}

What does it mean to utter the same sentence, assert the same proposition,
or transmit the same information repeatedly? If the addressee already
understands and accepts what was said, saying it again may seem redundant.
It may even appear to run counter to Grice's \emph{Cooperative Principle},
a central idea in \emph{pragmatics}, the branch of linguistics concerned
with language use in context \citep[pp.~45--46]{grice1975}.

The apparent tension arises from Grice's \emph{maxims of Quantity}.
Speakers are expected to give as much information as the exchange
requires and no more. Does this rule out telling people what they
already know \citep[p.~345]{walker1992}? For Grice, what cooperation
requires depends on the stage of the conversation.
As \citet{walker1992} observes, repeating information can bring
an agreed point back into focus or provide evidence that the
participants share a belief.

What counts as a repetition depends on whether we compare the words,
the propositions expressed, the acts performed in speaking, or the
signals transmitted. The following classification is our own.
We illustrate the categories using both examples documented in the
literature and examples constructed for the present discussion.
The categories overlap, since one utterance may serve several
purposes \citep[pp.~584--585]{tannen1987}.

% Number the categories independently of the manuscript's tables.
\newcounter{repetitioncase}
\renewcommand{\therepetitioncase}{(\roman{repetitioncase})}
\newcommand{\repetitionrow}[1]{\refstepcounter{repetitioncase}\label{rep:#1}\therepetitioncase}
\newcommand{\repetitionref}[1]{\noindent\textbf{\ref{rep:#1}}\enspace}
\begin{center}
\begin{minipage}{\linewidth}
\small
\setlength{\tabcolsep}{0pt}
\renewcommand{\arraystretch}{1.13}
\begin{tabular*}{\linewidth}{@{}r@{\enspace}l@{\extracolsep{\fill}}l@{}}
\toprule
\multicolumn{2}{@{}l}{\textbf{Category}} & \textbf{Examples} \\
\midrule
\repetitionrow{context} & Context and force & Reference, emphasis, reminders \\
\repetitionrow{social} & Social interaction & Turn-taking, teasing, greetings \\
\repetitionrow{cognition} & Cognition and affect & Recall, reassurance, semantic satiation \\
\repetitionrow{delivery} & Delivery & Retransmission, error correction, new listeners \\
\repetitionrow{timing} & Timing and rhythm & Coordination, Morse code \\
\repetitionrow{evidence} & Evidence & Independent reports, heartbeats \\
\repetitionrow{action} & Action & Cumulative and idempotent commands \\
\repetitionrow{knowledge} & Knowledge & Self-refutation, learning from reports of ignorance \\
\bottomrule
\end{tabular*}
\end{minipage}
\end{center}

\repetitionref{context}Consider the message ``Tomorrow's meeting
starts at ten.'' Sent again a week later, it may announce a different
meeting. In the philosophy of language, ``tomorrow'' is an
\emph{indexical}, an expression whose reference depends on the
context of utterance \citep{kaplan1989}. Now suppose a
colleague says, ``The meeting starts at ten.'' Half an hour later,
on our way to the meeting, we suggest stopping for coffee. The
colleague replies, ``The meeting starts at ten.'' We may remember
the time perfectly well and still take the reply as a reason to
keep walking. The first utterance announces the starting time,
and the second serves as a reminder. Both utterances express the same proposition.
In \emph{speech act theory}, a field shared by linguistics
and the philosophy of language, these uses of the same sentence
differ in \emph{illocutionary force} \citep{austin1975}.

\repetitionref{social}Repetition can help a speaker hold the floor
\citep{tannen1987}. In \emph{psycholinguistics}, the study of how
people produce and understand language, \citet{clarkWasow1998}
describe how speakers start a phrase, pause to plan, and start it
again. A listener, in turn, may use repetition to bring an exchange
to a close. Drawing on \emph{conversation analysis}, an approach to
social interaction in linguistics and sociology, \citet{stivers2004}
shows how ``All right, all right, all right'' spoken as a unit can
signal that the other speaker has pursued a point long enough.
Repetition can lend emphasis to a request or give it a teasing
or insistent tone. Daily greetings illustrate \emph{phatic communion},
the use of talk to maintain social ties \citep{laver1975}.

\repetitionref{cognition}We sometimes repeat words to ourselves,
as when we say ``It's all right, it's all right'' for reassurance.
In \emph{cognitive psychology}, studies of \emph{distributed practice}
show that the best spacing of repetitions for later recall depends
on how long we need to remember the material \citep{cepedaEtAl2006}.
Rapid repetition can make a familiar word briefly seem meaningless
(\emph{semantic satiation}, \citealp{strobergEtAl2017}).

\repetitionref{delivery}A duplicate may be accidental. Senders may forget
that they have sent a message or suspect that it was lost, misheard,
or misunderstood. In an
exchange studied by \citet[Example~5]{laursen2005}, the sender waits
seven minutes for a reply and resends the same text. Resending
it invites a reply while leaving open the possibility that the
original never arrived.
A repeated broadcast may reach new listeners. In \emph{coding theory},
redundancy can protect against transmission errors. A \emph{repetition
code} that sends each bit three times lets the receiver correct one
error per group by majority vote \citep[Section~1.2]{mackay2003}.

\repetitionref{timing}A rhythmic call can keep a rowing crew in time. In
telecommunications, timing can even determine which symbols were
sent. In \emph{International Morse code}, three dots spell ``S'' if
each gap lasts as long as one dot. If each gap lasts as long as
three dots, the same pulses spell ``EEE'' \citep{itu2009morse}.

\repetitionref{evidence}Three independent witnesses can provide
stronger evidence than three copies of one report. Yet in experiments
in \emph{social psychology}, hearing one person repeat an opinion made
it seem more widely shared, even when listeners knew it came from
one person \citep{weaverEtAl2007}. Identical signals from a single
source can also supply fresh evidence. In distributed computing, each
new \emph{heartbeat} indicates that a server was still running when it
sent the signal.

\repetitionref{action}Each execution of ``Take one step'' moves a
robot farther. Repeating ``Switch on the lamp'' leaves the lamp on.
In mathematics and computer science, an operation whose repeated
application has the same effect as a single application is called
\emph{idempotent}.

\repetitionref{knowledge}An announcement about what its listeners
know can be \emph{self-refuting}. Consider the \emph{Moore sentence}
``It is raining and you do not know it''
\citep[p.~512, n.~11]{velazquezQuesadaEtAl2013}. If I announce this
truthfully and you learn from my announcement that it is raining,
an immediate repetition is false. A report of ignorance can also
remain true for several rounds and convey new information each time.
In the \emph{muddy children puzzle} \citep{faginEtAl1995},
each round in which all the children report that they do not know
whether they are muddy rules out further possibilities.

Now suppose we abstract away from the pragmatic, social, and psychological effects of repetition illustrated in (i)–(iii). Suppose further that communication is perfect (iv), that timing plays no role (v), that no independent evidence concerning the underlying facts is supplied (vi), and that the message calls for no action (vii). Can repetition still make a difference?

This paper studies \emph{iterated public announcements} in which a group of agents receives a single fixed formula $\varphi$, whose content may
itself refer to what agents know or believe (viii). The setting is
\emph{dynamic epistemic logic}, the branch of modal logic concerned
with changes in knowledge and belief.
In \emph{public announcement logic} (PAL), a truthful announcement restricts
the model to states satisfying the formula \citep{plaza2007}.
In \emph{believed public announcement logic} (BPAL), the update
retains all states and deletes accessibility arrows whose targets
fail to satisfy the formula
\citep{GerbrandyGroeneveld1997,agotnesVanDitmarschWang2018}.
This lets us follow the same state even when the formula becomes
false there.

One way to study iterated public announcements is to add an
iteration operator to the language. \citet{millerMoss2005} prove that
satisfiability is undecidable for several fragments of the resulting
logic of \emph{iterated modal relativization}.
\citet{agotnesVanDitmarschWang2018} introduce the notions of \emph{true lies} and \emph{impossible lies} and study their properties as well as the sequences of truth
values a formula can take under its own iterated announcement.
\citet{yamada2026Eventual} studies eventual and persistent truth and falsity under iterated announcements, distinguishing the cases according to the initial truth value of the announced formula. \citet{yamada2026Classification} classifies truth patterns under iterated announcements.

In public announcement logic, \citet[\S~2.4]{vanBenthem2007} calls
the first fixed point of this iteration the \emph{announcement limit}.
He asks (\S~6.1) whether a formula that becomes common knowledge
at every such limit must do so within a uniformly bounded number
of steps. \citet{yamada2026Operators} introduces \emph{public announcement operators} and studies their properties including the \emph{stabilization rank}, which is the first ordinal stage at which the model reaches a fixed point. In the setting of \emph{iterated belief
revision}, \citet{baltagSmets2009,baltagSmets2011} show that simple
beliefs can stabilize even as the model cycles under repeated
\emph{radical upgrades}, which give priority to states satisfying
the new information. For pointed models, \citet{KleinRendsvig2020}
characterize \emph{logical convergence} in terms of the \emph{Stone
topology}, in which formulas define basic open sets.

In this paper, we first define several notions of stabilization and convergence of models, pointed models, and truth of formulas under iterated announcements of $\varphi$. We then analyze their logical relationships for all possible combinations of at most one fixed object, a converging object, and a quantifier order as summarized in Table~\ref{tab:bpal-quantifier-orders-global} in Section~\ref{sec:logic}. In particular, we show that when a model $M$ is fixed, uniform logical convergence of $M$ over states is equivalent to uniform truth stabilization over states for each formula (Theorem~\ref{thm:stabilization-convergence-models}). We also show that when a pointed model $M,w$ is fixed, stabilization of $M,w$ modulo logical equivalence strictly implies logical convergence of $M,w$ and truth stabilization of every formula at $M,w$, and that the latter two are equivalent (Theorem~\ref{thm:stabilization-convergence-pointed}). \citet[Theorem~25]{yamada2026Operators} shows that finite stabilization of each model is equivalent to uniform finite model stabilization. When nothing is fixed, we extend this equivalence to six conditions on truth stabilization, including pointwise stabilization for each pointed model and formula (Theorem~\ref{thm:truth-stabilization-formulas}). 

We also analyze stabilization and convergence of knowledge, belief, and possibility, as well as knowing whether and ignorance. We show that logical convergence of pointed models is equivalent to that of knowledge, belief, and possibility, which strictly imply logical convergence of knowing whether and ignorance (Theorem~\ref{thm:logical-convergence-belief}). 
We also show that, for a fixed announcement formula and agent, stabilization of these notions over all pointed models is equivalent to that of truth over all pointed models. This is also equivalent to requiring that, in every pointed model, belief remain consistent at stage $\omega$ whenever belief remains consistent at every finite stage (Theorem~\ref{thm:stabilization-turh-belief-possibility}). Finally, we investigate  the acquisition and loss of knowledge, belief, and possibility. \citet[Proposition~7]{agotnesVanDitmarschWang2018} show that a single formula can realize any prescribed infinite binary sequence of truth values under its own iterated announcement. We show that truth, knowledge, belief, and possibility can all follow the same prescribed sequence with both the announcement formula and the observation formula fixed (Theorem~\ref{thm:belief-set-dynamics}).

This paper is structured as follows. Section~\ref{sec:basic-definitions} gives basic definitions of formulas and models and Section~\ref{sec:logic} defines several notions of stabilization and convergence of models, pointed models, and truth and analyzes their properties. Section~\ref{sec:stabilization-knowledge-belief-possibility} defines and analyzes those of knowledge, belief, possibility, knowing whether, and ignorance. Section~\ref{sec:concluding-remarks} concludes the paper and discusses directions for future research.

A Lean formalization is available at \url{https://github.com/eiyamada/lean-paper-formalizations}.
\section{Basic definitions}\label{sec:basic-definitions}
We first list several basic definitions. Let $G$ be a nonempty finite set of agents and $\mathbf{Prop}$ be a countably infinite set of proposition letters.
\begin{definition}\label{def:epistemic-language}
  Define \textit{formulas} in multi-agent epistemic logic $\mathcal{L}$ by
  \begin{equation*}
    \varphi::=p\mid\lnot\varphi\mid\varphi\land\psi\mid\Box_i\varphi\quad(p\in \mathbf{Prop},\quad i\in G).
  \end{equation*}
\end{definition}

\begin{definition}[\citealp{agotnesVanDitmarschWang2018}]\label{def:believed-public-announcement-language}
  Define \textit{formulas} in believed public announcement logic $\mathcal{L}_{\text{BPAL}}$ by
  \begin{equation*}
    \varphi::=p\mid\lnot\varphi\mid \varphi\land\psi\mid \Box_i\varphi\mid [\uparrow\varphi]\psi\quad (p\in\mathbf{Prop},\quad i\in G).
  \end{equation*}
\end{definition}
Other propositional connectives are understood as abbreviations and we define duals by $\Diamond_i\varphi:=\lnot\Box_i\lnot\varphi$ and $\langle \uparrow \varphi\rangle\psi:=\lnot[\uparrow\varphi]\lnot\psi$.
The two languages are known to be equally expressive via reduction axioms. See Section 2 of \citet{agotnesVanDitmarschWang2018}.
\begin{definition}
  Define the \emph{modal depth} $md(\varphi)$ of a formula $\varphi\in\mathcal L$ recursively by
  \begin{align*}
    md(p)&=0\quad(p\in\mathbf{Prop}),\quad md(\lnot\varphi)=md(\varphi),\\md(\varphi\land\psi)&=\max\{md(\varphi),md(\psi)\},\quad md(\Box_i\varphi)=md(\varphi)+1\quad (i\in G).
  \end{align*}
\end{definition}
\begin{definition}\label{def:models}
  A \textit{model} is a tuple $M=(W,\{R_i\}_{i\in G},V)$ where $W$ is a non-empty set of \textit{states}, for each $i\in G$, $R_i$ is a binary relation on $W$ (\textit{accessibility relation}), and $V\colon \mathbf{Prop}\to 2^W$ is a \textit{valuation function}. A \emph{pointed model} is a tuple $M,w$ with $w$ a state in $M$.
\end{definition}

Let $R^*$ and $R^+$ be the reflexive transitive closure and the transitive closure, respectively, of a binary relation $R$.
\begin{definition}\label{def:submodels}
  A model $M'=(W',\{R_i'\}_{i\in G},V')$ is a \textit{submodel} of $M=(W,\{R_i\}_{i\in G},V)$ (written $M'\subseteq M$) iff $W'\subseteq W$, $R_i'=R_i\cap (W'\times W')$ for all $i\in G$, and $V'(p)=V(p)\cap W'$ for all $p\in\mathbf{Prop}$. The \textit{generated submodel} of $M$  at $w$ is the submodel $M_w=(W_w,\{R_{iw}\}_{i\in G},V_w)$ with $W_w=\{v\in W\colon w\left(\bigcup_{i\in G}R_i\right)^*v\}$.
\end{definition}

For a formula $\varphi$ and a model $M$, let $\llbracket\varphi\rrbracket_M:=\{w\in W\colon M,w\models\varphi\}$ be the set of states in which $\varphi$ holds.
\begin{definition}\label{def:relativized-model}
  Let $M=(W,\{R_i\}_{i\in G},V)$ be a model and $\varphi$ be a formula.
  The \emph{relativization} of $M$ to $\varphi$ under believed public announcement is the model $M|\varphi=(W, \{R_i|\varphi\}_{i\in G}, V)$ with $R_i|\varphi=R_i\cap (W\times \llbracket \varphi\rrbracket_M)$.
\end{definition}
We sometimes use the mutual knowledge/belief operator $E_G$ and the common knowledge/belief operator $C_G$ without adding them to the language being considered.
\begin{definition}\label{def:semantics}
  Let $M=(W,\{R_i\}_{i\in G},V)$ be a model. Define truth as follows.
  \begin{enumerate}
    \item $M,w\models p\iff w\in V(p)$.
    \item $M,w\models\lnot\varphi\iff M,w\not\models\varphi$.
    \item $M,w\models\varphi\land\psi\iff M,w\models\varphi\text{ and }M,w\models\psi$.
    \item $M,w\models\Box_i\varphi\iff M,v\models\varphi$ for all $v$ with $wR_iv$.
    \item $M,w\models[\uparrow\varphi]\psi\iff M|\varphi, w\models\psi$.
     \item $M,w\models E_G\varphi\iff M,v\models\varphi$ for all $i\in G$ and $v$ with $wR_iv$.
    \item $M,w\models C_G\varphi
  \iff
  M,v\models\varphi\text{ for all }v\in W
  \text{ with }w\left(\bigcup_{i\in G}R_i\right)^+v$
  \end{enumerate}
\end{definition}

We say that a formula $\varphi$ is \emph{valid} in a model $M$ (written $M\models \varphi$) if $M,w\models \varphi$ for all $w\in M$. A \emph{frame} is a tuple $F=(W,\{R_i\}_{i\in G})$, and a model $M=(W,\{R_i\}_{i\in G},V)$ is \emph{based on} $F$.
Throughout the paper, we mainly have the classes of frames K, KD, K45, KD45, and S5 in mind. Unless otherwise stated, all models are arbitrary Kripke models (K-models). When a class of models or frames is specified, quantification over initial models and pointed models is understood relative to that class. Let $\mathcal{F}$ be a class of frames. We say that $\varphi$ is \emph{satisfiable} in $\mathcal{F}$ if there is a pointed model $M,w$ based on a frame in $\mathcal{F}$ such that $M,w\models\varphi$. Also, $\varphi$ is valid in $\mathcal{F}$ (written $\models_{\mathcal{F}}\varphi$) if $M,w\models\varphi$ for all pointed models $M,w$ based on a frame in $\mathcal{F}$. A model $M=(W,\{R_i\}_{i\in G},V)$ is \emph{finite} if $W$ is finite and \emph{image-finite} if for every $w\in W$ and $i\in G$, the successor set $R_i(w)=\{v\in W\colon wR_iv\}$ of $w$ is finite.

We also consider transfinitely iterated announcements. Let $\mathrm{Ord}$ be the class of ordinals. Throughout the paper, we use $n$ and $N$ for natural numbers and $\alpha,\beta,\gamma,\ldots$ for ordinals. Also, $\exists n$ and $\exists\alpha$, for example, are understood to range over the natural numbers and the ordinals, respectively. 
\begin{definition}\label{def:transfinite-iteration}
  Let $M=(W,\{R_i\}_{i\in G},V)$ be a model and $\varphi$ be a formula.
  For each ordinal $\alpha$, define the \emph{iterated updated model}
  $M|^\alpha\varphi=(W,\{R_i^\alpha\}_{i\in G},V)$ by transfinite recursion:
  \begin{itemize}
    \item $M|^0\varphi:=M$.
    \item $M|^{\alpha+1}\varphi:=(M|^\alpha\varphi)|\varphi$ for every ordinal $\alpha$.
    \item For every nonzero limit ordinal $\lambda$,
    \begin{equation*}
      M|^\lambda\varphi:=
      \left(W,\left\{\bigcap_{\beta<\lambda}R_i^\beta\right\}_{i\in G},V\right).
    \end{equation*}
  \end{itemize}
  When $\varphi$ is fixed, we abbreviate $M|^\alpha\varphi$ by $M^\alpha$.
\end{definition}
\begin{definition}\label{def:truth-sequence}
    For formulas $\varphi,\,\psi$, a pointed model $M,w$, and an ordinal $\alpha$, put
\[
\sigma_\alpha^{M,w}(\psi;\varphi):=
\begin{cases}
1 & \text{if } M|^\alpha\varphi,w\models\psi,\\
0 & \text{if } M|^\alpha\varphi,w\models\lnot\psi.
\end{cases}
\]
We also write $\sigma_\alpha^{M,w}=\sigma_\alpha^{M,w}(\psi;\varphi)$ when the formulas considered are clear from the context. Also put $\sigma_\alpha^{M,w}(\varphi)=\sigma_\alpha^{M,w}(\varphi;\varphi)$.

\end{definition}
Finally, for each formula $\varphi$, define the \emph{public announcement operator} $U_\varphi$ as $U_\varphi(M)=M|\varphi$ for all models $M$.
\section{Stabilization and convergence of models, pointed models, and truth}\label{sec:logic}
 Table~\ref{tab:bpal-quantifier-orders-global} summarizes the cases considered in this section.
\begin{table}[htbp]
\centering
\caption{Quantifier orders for stabilization and convergence under iterated announcements of $\varphi$.}
\label{tab:bpal-quantifier-orders-global}
\small
\setlength{\tabcolsep}{2.5pt}
\renewcommand{\arraystretch}{1.4}
\begin{tabular}{@{}lccccc@{}}
\toprule
 & \multicolumn{5}{c}{Converging object} \\
\cmidrule(l){2-6}
Fixed objects & Models & \shortstack{Pointed\\models}
 & \shortstack{Truth at \(w\)\\fixed \(\psi\)}
 & \shortstack{Truth at \(w\)\\all formulas}
 & \shortstack{Global validity\\\(M^n\models\psi\)} \\
\midrule
None
 & \cellcolor{bpalGreen}\(\begin{gathered}
   N^{\bpalref{T}{thm:truth-stabilization-formulas}},\\[-1pt]
   N_M^{\bpalref{T}{thm:truth-stabilization-formulas}}
   \end{gathered}\)
 & \cellcolor{bpalGreen}\hyperlink{note:pointed-equality}{As for Models}
 & \cellcolor{bpalGreen}---
 & \cellcolor{bpalGreen}\(\begin{gathered}
   \rule{0pt}{2.9ex}N^{\bpalref{T}{thm:truth-stabilization-formulas}},N_M^{\bpalref{T}{thm:truth-stabilization-formulas}},N_{M,w}^{\bpalref{T}{thm:truth-stabilization-formulas}},\\[-1pt]
   N_\psi^{\bpalref{T}{thm:truth-stabilization-formulas}},N_{M,\psi}^{\bpalref{T}{thm:truth-stabilization-formulas}},N_{M,w,\psi}^{\bpalref{T}{thm:truth-stabilization-formulas}}\rule[-1.1ex]{0pt}{0pt}
   \end{gathered}\)
 & \(\begin{gathered}
   \rule{0pt}{2.9ex}N,N_M,\\[-1pt]
   N_\psi,N_{M,\psi}\rule[-1.1ex]{0pt}{0pt}
   \end{gathered}\) \\
\hline
\(M\)
 & \cellcolor{bpalGreen}\(\begin{gathered}
   \rule{0pt}{2.9ex}N^{\bpalref{T}{thm:stabilization-convergence-models}},\\[-1pt]
   N_\psi^{\bpalref{T}{thm:stabilization-convergence-models}},\\[-1pt]
   N_{w,\psi}^{\bpalref{T}{thm:stabilization-convergence-models}}\rule[-1.1ex]{0pt}{0pt}
   \end{gathered}\)
 & \cellcolor{bpalGreen}\hyperlink{note:pointed-equality}{\(\begin{gathered}\text{As for Models}\\[-1pt](N\text{ only})\end{gathered}\)}
 & \cellcolor{bpalGreen}---
 & \cellcolor{bpalGreen}\(\begin{gathered}
   \rule{0pt}{2.9ex}N^{\bpalref{T}{thm:stabilization-convergence-models}},N_w^{\bpalref{T}{thm:stabilization-convergence-models}},\\[-1pt]
   N_\psi^{\bpalref{T}{thm:stabilization-convergence-models}},N_{w,\psi}^{\bpalref{T}{thm:stabilization-convergence-models}}\rule[-1.1ex]{0pt}{0pt}
   \end{gathered}\)
 & \(N,N_\psi\) \\
\hline
\((M,w)\)
 & \cellcolor{bpalGreen}---
 & \cellcolor{bpalGreen}\hyperlink{note:pointed-equality}{As for Models}
 & \cellcolor{bpalGreen}---
 & \cellcolor{bpalGreen}\(N^{\bpalref{T}{thm:stabilization-convergence-pointed}},N_\psi^{\bpalref{T}{thm:stabilization-convergence-pointed}}\)
 & \(N,N_\psi\) \\
\hline
\(\psi\)
 & \cellcolor{bpalGreen}---
 & \cellcolor{bpalGreen}---
 & \cellcolor{bpalGreen}\(\begin{gathered}
   \rule{0pt}{2.9ex}N^{\bpalref{T}{thm:truth-stabilization-single}},N_M^{\bpalref{T}{thm:truth-stabilization-single}},\\[-1pt]
   N_{M,w}^{\bpalref{T}{thm:truth-stabilization-single}}\rule[-1.1ex]{0pt}{0pt}
   \end{gathered}\)
 & \cellcolor{bpalGreen}---
 & \(N,N_M\) \\
\hline
\(M,\psi\)
 & \(N\) & \(N\) & \(N,N_w\) & --- & \(N\) \\
\hline
\((M,w),\psi\)
 & \(N\) & \(N\) & \(N\) & --- & \(N\) \\
\bottomrule
\end{tabular}
\par\medskip
\begin{minipage}{\linewidth}
\footnotesize
Shading marks the cases studied here. Superscripts refer to theorems, and dashes mark redundant cases.
Subscripts indicate which varying parameters the bound \(N\) for stabilization or convergence may depend on.
For example, \(N_w\) in row \(M\) means
\(\forall w\in W_M\,\exists N<\omega\,\forall\psi\in\mathcal L\).
In row \(M\) under \emph{Models}, \(N_\psi\) and \(N_{w,\psi}\) refer to uniform logical convergence over states and statewise logical convergence, respectively.
\emph{As~for~Models} refers only to stabilization modulo equality, since \((M^n,w)=(M^N,w)\) iff \(M^n=M^N\).
\end{minipage}
\end{table}
\subsection{Stabilization and convergence of models}
In this subsection, we define stabilization and convergence of models. We first define several equivalence relations between models since it is possible to consider stabilization and convergence not only under literal equality but also under several other equivalence relations. 
\begin{definition}[Equivalence relations between models]\label{def:model-comparisons}
  Let $M=(W,\{R_i\}_{i\in G},V)$ and $M'=(W',\{R_i'\}_{i\in G},V')$ be models.
  \begin{itemize}
       \item \emph{Equality.} We write $M=M'$ iff $W=W'$, $R_i=R_i'$ for all $i\in G$, and $V=V'$.
    \item \emph{Isomorphism.} A bijection $f\colon W\to W'$ is an \emph{isomorphism} from $M$ to $M'$ iff, for all $x,y\in W$, $i\in G$, and $p\in\mathbf{Prop}$,
    \begin{equation*}
      x\in V(p)\iff f(x)\in V'(p),
      \qquad
      xR_i y\iff f(x)R_i'f(y).
    \end{equation*}
    We write $M\cong M'$ iff such an isomorphism exists.

    \item \emph{Total bisimilarity.} A nonempty relation $Z\subseteq W\times W'$ is a \emph{bisimulation} between $M$ and $M'$ iff, whenever $xZy$, the following conditions hold:
    \begin{itemize}
      \item \emph{Atoms:} for every $p\in\mathbf{Prop}$, $x\in V(p)$ iff $y\in V'(p)$.
      \item \emph{Forth:} for every $i\in G$ and $x'\in W$ with $xR_i x'$, there is a $y'\in W'$ such that $yR_i'y'$ and $x'Zy'$.
      \item \emph{Back:} for every $i\in G$ and $y'\in W'$ with $yR_i'y'$, there is an $x'\in W$ such that $xR_i x'$ and $x'Zy'$.
    \end{itemize}
    A bisimulation $Z$ is \emph{total} iff
    \begin{equation*}
      \forall x\in W\ \exists y\in W':xZy,
      \qquad
      \forall y\in W'\ \exists x\in W:xZy.
    \end{equation*}
    We write $M\sim_{\mathrm{tot}}M'$ iff a total bisimulation between $M$ and $M'$ exists (cf.\ \citealp{bozzelliEtAl2014}).
    \item \emph{Global logical equivalence.} We write $M\equiv_{\mathcal{L}}M'$ iff
    \begin{equation*}
      \forall\psi\in\mathcal{L},\qquad
      M\models\psi\iff M'\models\psi.
    \end{equation*}
  \end{itemize}
\end{definition}
Write $M\sim M'$ iff there is a nonempty bisimulation between $M$ and $M'$. This relation on models need not be transitive. In fact, consider the models $A$, $B$, $C$ with empty accessibility relations where $A$ consists of a single $p$-state, $B$ consists of two isolated states with $p$ true at one state while $p$ is false at the other state, and $C$ consists of a single $\lnot p$ state. Let all other proposition letters be false at every state of all three models. Then, we have $A\sim B$ and $B\sim C$ but $A\not\sim C$ since there is no bisimulation that connects the $p$-state in $A$ with the $\lnot p$ state in $C$. This is why we consider total bisimulations instead.

We now define stabilization of models modulo equivalence relations.
\begin{definition}[Stabilization of models]\label{def:model-stabilization}
  Let $\approx\in\{=,\cong,\sim_{\mathrm{tot}},\equiv_{\mathcal{L}}\}$.
  \begin{itemize}
    \item \emph{Finite stabilization.}
    A sequence of models $(M_n)_{n<\omega}$ \emph{finitely stabilizes modulo $\approx$} iff
    \begin{equation*}
      \exists N<\omega\ \forall n<\omega,\qquad
      n\ge N\ \Longrightarrow\ M_n\approx M_N.
    \end{equation*}

    \item \emph{Transfinite stabilization.}
    A family of models $(M_\alpha)_{\alpha\in\mathrm{Ord}}$ \emph{transfinitely stabilizes modulo $\approx$} iff
    \begin{equation*}
      \exists\alpha\ \forall\beta\ge\alpha,\qquad
      M_\beta\approx M_\alpha.
    \end{equation*}
    For a family $(M_\beta)_{\beta<\lambda}$ indexed by a nonzero limit ordinal $\lambda$, stabilization is defined analogously by restricting both indices to ordinals below $\lambda$.
  \end{itemize}
\end{definition}
We next define convergence of models.
\begin{definition}[Convergence of models]\label{def:model-logical-convergence}
  Let $(M_n)_{n<\omega}$ be a sequence of models, where
  $M_n=(W_n,\{R_i^n\}_{i\in G},V_n)$, and let
  $M=(W,\{R_i\}_{i\in G},V)$ be a model.
\begin{itemize}  
    \item \emph{Statewise logical convergence.}
    Suppose that $W_n=W$ for all $n$.
    $(M_n)_{n<\omega}$ logically converges to $M$ at every state iff
    \begin{equation*}
      \begin{gathered}
        \forall w\in W\ \forall\psi\in\mathcal{L}\
        \exists N\ \forall n\ge N,\\
        M_n,w\models\psi\iff M,w\models\psi.
      \end{gathered}
    \end{equation*}

    \item \emph{Uniform logical convergence over states.}
    Suppose that $W_n=W$ for all $n$.
    $(M_n)_{n<\omega}$ logically converges to $M$ uniformly over states iff
    \begin{equation*}
      \begin{gathered}
        \forall\psi\in\mathcal{L}\ \exists N\
        \forall n\ge N\ \forall w\in W,\\
        M_n,w\models\psi\iff M,w\models\psi.
      \end{gathered}
    \end{equation*}
  \end{itemize}
  The transfinite versions are defined similarly.
  \end{definition}
\subsection{Stabilization and convergence of pointed models}
In this subsection, we define stabilization and convergence of pointed models. We first define equivalence relations between pointed models as we did for models. This time, global logical equivalence between models is removed while the notions of bisimilarity and logical equivalence between pointed models are added.  
\begin{definition}[Equivalence relations between pointed models]\label{def:pointed-model-comparisons}
  Let $M,w$ and $M',w'$ be pointed models.
  \begin{itemize}
    \item \emph{Equality.} We write $(M,w)=(M',w')$ iff $M=M'$ and $w=w'$.

    \item \emph{Isomorphism.} We write $(M,w)\cong(M',w')$ iff there is an isomorphism $f$ from $M$ to $M'$ such that $f(w)=w'$.

    \item \emph{Total bisimilarity.} We write $(M,w)\sim_{\mathrm{tot}}(M',w')$ iff there is a total bisimulation $Z$ between $M$ and $M'$ such that $wZw'$.

    \item \emph{Bisimilarity.} We write $(M,w)\sim(M',w')$ iff there is a bisimulation $Z$ between $M$ and $M'$ such that $wZw'$.

    \item \emph{Logical equivalence.} We write $(M,w)\equiv_{\mathcal{L}}(M',w')$ iff
    \begin{equation*}
      \forall\psi\in\mathcal{L},\qquad
      M,w\models\psi\iff M',w'\models\psi.
    \end{equation*}
We write $\equiv_{\mathcal{L}}$ as $\equiv$ when the language considered is clear from the context.
  \end{itemize}
\end{definition}

Stabilization of pointed models is defined as in Definition~\ref{def:model-stabilization}, allowing $\approx\in\{=,\cong,\sim_{\mathrm{tot}},\sim,\equiv_{\mathcal{L}}\}$. We next define convergence of pointed models, for which we only give the notion of logical convergence introduced by \cite{KleinRendsvig2020}.\footnote{Strictly speaking, \citet{KleinRendsvig2020} define logical convergence on a \emph{modal space}, which is the quotient of a set of pointed Kripke models by logical equivalence. They show that logical convergence coincides with convergence in the Stone topology on this space (Proposition~2).}

\begin{definition}[Convergence of pointed models]\label{def:pointed-model-convergence}
  Let $(M_n,w_n)_{n<\omega}$ be a sequence of pointed models and let $(M,w)$ be a pointed model.
  \begin{itemize}
    \item \emph{Logical convergence} (cf.\ \citealp{KleinRendsvig2020}).
    $(M_n,w_n)_{n<\omega}$ logically converges to $(M,w)$, written $(M_n,w_n)\to_{\mathcal{L}}(M,w)$, iff
    \begin{equation*}
      \begin{gathered}
        \forall\psi\in\mathcal{L}\ \exists N\ \forall n\ge N,\qquad
        M_n,w_n\models\psi\iff M,w\models\psi.
      \end{gathered}
    \end{equation*}
  \end{itemize}
  The transfinite version is defined similarly.
\end{definition}
\subsection{Stabilization and convergence of truth}
In this subsection, we define stabilization and convergence of truth, both for a single fixed formula and for all formulas. 
\begin{definition}[Stabilization and convergence of truth]\label{def:truth-stabilization}
  Let $\psi$ be a formula and $(M_n,w_n)_{n<\omega}$ be a sequence of pointed models.
  The truth of $\psi$ \emph{finitely stabilizes} along $(M_n,w_n)_{n<\omega}$ iff
  \begin{equation*}
    \begin{gathered}
      \exists N<\omega\ \forall n\ge N,\quad
      M_n,w_n\models\psi\iff M_N,w_N\models\psi.
    \end{gathered}
  \end{equation*}
  Equivalently, the sequence of truth values of $\psi$ at $(M_n,w_n)$ converges in the discrete space $\{0,1\}$. The transfinite version is defined similarly. Truth stabilization for all formulas is defined analogously. Here $N$ may depend on $\psi$. Uniform stabilization over formulas requires a single $N$ for all $\psi\in\mathcal L$.
\end{definition}
Note that in particular, stabilization of the truth of $\psi$ under iterated announcements of $\varphi$ can be written using $\{\sigma_n^{M,w}(\psi;\varphi)\}_{n<\omega}$ as \(\exists N<\omega\,\forall n\ge N,\ \sigma_n^{M,w}(\psi;\varphi)=\sigma_N^{M,w}(\psi;\varphi)\).
\begin{remark}[Logical convergence without finite stabilization modulo $\equiv_{\mathcal{L}}$]\label{rem:logical-convergence-without-stabilization}
  Clearly, finite stabilization of a pointed model $M,w$ modulo $\equiv_{\mathcal{L}}$ ($\exists N\ \forall n\geq N\ \forall\psi,\quad M^n,w\models\psi\Leftrightarrow M^N,w\models\psi$) implies logical convergence to some pointed model $(B,b)$ under iterated announcements of $\varphi$:
  \[
    \exists(B,b)\ \forall\psi\ \exists N\ \forall n\geq N,\qquad
    M^n,w\models\psi\iff B,b\models\psi.
  \]
  However, logical convergence need not imply finite stabilization modulo $\equiv_{\mathcal L}$. In fact,
  enumerate $\mathbf{Prop}=\{p_k:k<\omega\}$ and fix an agent $i\in G$.
  Define an initial model $A=(W,\{R_j\}_{j\in G},V)$ by
  \begin{equation*}
    \begin{gathered}
      W=\{w\}\sqcup\omega,\qquad V(p_k)=\{k\}\quad(k<\omega),\\
      R_i=\{(w,k):k<\omega\}\cup\{(k+1,k):k<\omega\},\\
      R_j=\varnothing\qquad(j\in G\setminus\{i\}).
    \end{gathered}
  \end{equation*}
  Put $\varphi=\Diamond_i\top$ and $A^n=A|^n\varphi$.
  Induction on $n$ gives
  \begin{equation*}
    R_i^n=\{(w,k):n\le k<\omega\}\cup\{(k+1,k):n\le k<\omega\}.
  \end{equation*}
  Let $M=(W,\{R_j\}_{j\in G},V_0)$ have the same frame as $A$, with $V_0(p_k)=\varnothing$ for every $k$.
  Then $(A^n,w)\to_{\mathcal L}(M,w)$.
  To see this, fix a formula $\psi$ and take $n$ larger than every index of a proposition letter occurring in $\psi$.
  In the submodel of $A^n$ generated by $w$, all these letters are false.
  The map $w\mapsto w$, $k\mapsto k-n$ for $k\ge n$ is an isomorphism from the underlying frame of that generated submodel to the frame of $M$ and preserves the valuations of all letters occurring in $\psi$.
  Hence $A^n,w\models\psi$ iff $M,w\models\psi$ for all sufficiently large $n$.

  On the other hand, for $\psi_k=\Diamond_i p_k$,
  \begin{equation*}
    A^n,w\models\psi_k\iff n\le k,\qquad M,w\not\models\psi_k.
  \end{equation*}
  Thus the least index $N_{\psi_k}$ after which $\psi_k$ always agrees with its truth value at $(M,w)$ is $k+1$.
  These least stabilization times are unbounded.
  Moreover, $\psi_n$ distinguishes $(A^n,w)$ from $(A^{n+1},w)$ for every $n<\omega$, so the sequence does not finitely stabilize modulo $\equiv_{\mathcal L}$.

  Note also that for each $n<\omega$, we have $A^n\not\models\Box_i\neg p_n$
 and $A^{n+1}\models\Box_i\neg p_n$ so that $A^n\not\equiv_{\mathcal L}A^{n+1}$. Thus, the model $A$ does not finitely stabilize modulo $\equiv_\mathcal L$ and hence does not modulo $=$ or $\sim_{\text{tot}}$ unlike in the transfinite case (see Theorem~\ref{thm:stabilization-convergence-models}). 
\end{remark}

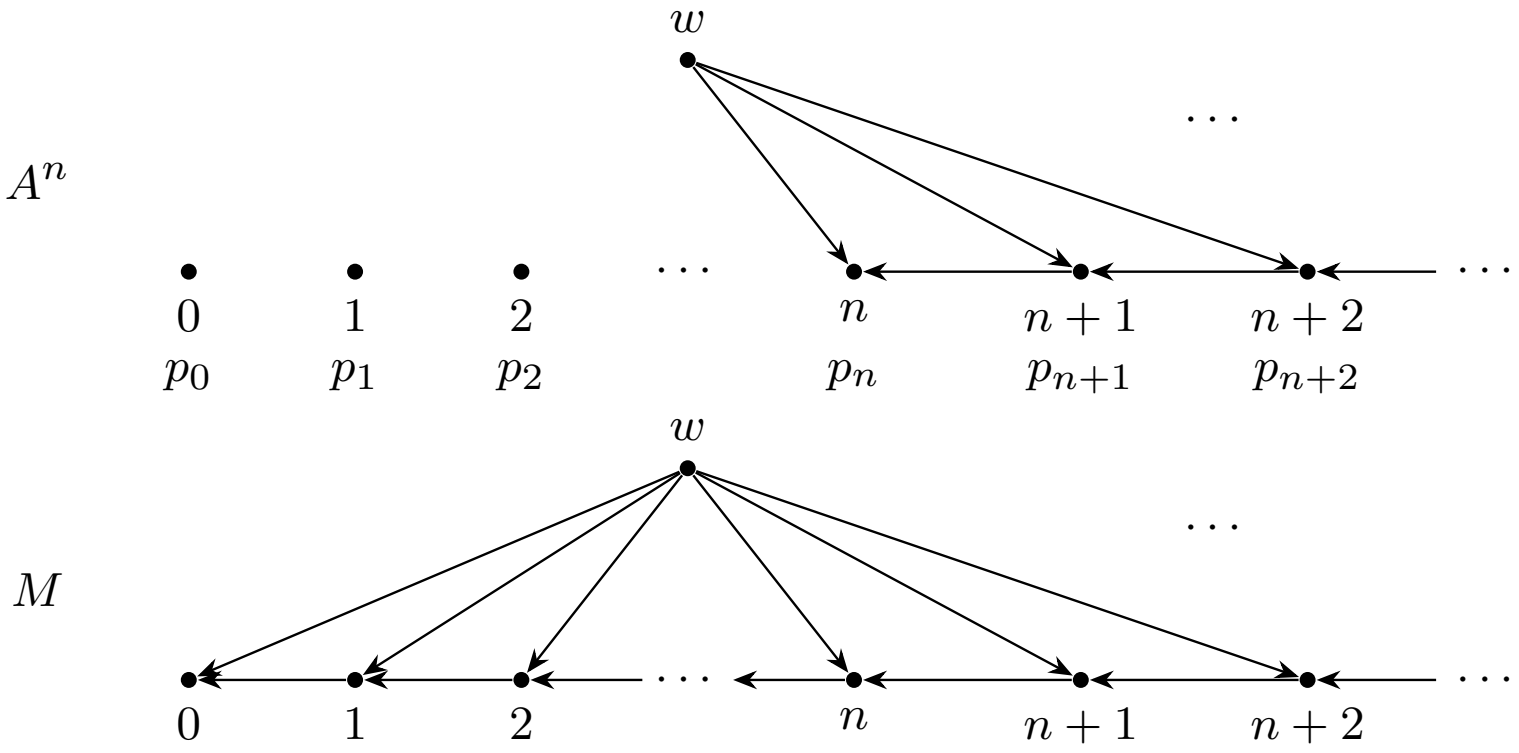
\begin{figure}[!ht]
  \centering
  \begin{tikzpicture}[
    x=1cm,y=1cm,
    font=\small,
    state/.style={circle,fill=black,inner sep=0pt,minimum size=3pt},
    access/.style={-{Stealth[length=4.5pt,width=3.5pt]},line width=0.45pt},
    state label/.style={anchor=north,inner sep=0pt}
  ]
    % A^n: all states remain, but states below n are isolated.
    \node at (-1,0.6) {$A^n$};
    \node[state,label=above:$w$] (aw) at (3.3,1.4) {};
    \foreach \name/\x/\index in {a0/0/0,a1/1.1/1,a2/2.2/2,an/4.4/n,anone/5.9/{n+1},antwo/7.4/{n+2}} {
      \node[state] (\name) at (\x,0) {};
      \node[state label] at (\x,-0.18) {$\index$};
      \node[state label] at (\x,-0.58) {$p_{\index}$};
    }
    \node at (3.3,0) {$\cdots$};
    \node at (8.6,0) {$\cdots$};
    \node at (6.8,1) {$\cdots$};
    \foreach \target in {an,anone,antwo}
      \draw[access] (aw) -- (\target);
    \draw[access] (anone) -- (an);
    \draw[access] (antwo) -- (anone);
    \draw[access] (8.25,0) -- (antwo);

    % M: the original frame, with every proposition letter false.
    \begin{scope}[yshift=-2.7cm]
      \node at (-1,0.6) {$M$};
      \node[state,label=above:$w$] (mw) at (3.3,1.4) {};
      \foreach \name/\x/\index in {m0/0/0,m1/1.1/1,m2/2.2/2,mn/4.4/n,mnone/5.9/{n+1},mntwo/7.4/{n+2}} {
        \node[state] (\name) at (\x,0) {};
        \node[state label] at (\x,-0.18) {$\index$};
      }
      \node at (3.3,0) {$\cdots$};
      \node at (8.6,0) {$\cdots$};
      \node at (6.8,1) {$\cdots$};
      \foreach \target in {m0,m1,m2,mn,mnone,mntwo}
        \draw[access] (mw) -- (\target);
      \draw[access] (m1) -- (m0);
      \draw[access] (m2) -- (m1);
      \draw[access] (3,0) -- (m2);
      \draw[access] (mn) -- (3.6,0);
      \draw[access] (mnone) -- (mn);
      \draw[access] (mntwo) -- (mnone);
      \draw[access] (8.25,0) -- (mntwo);
    \end{scope}
  \end{tikzpicture}
  \caption{The models $A^n$ and $M$ in Remark 16.}
  \label{fig:logical-convergence-without-stabilization}
  \parbox{\linewidth}{\figurecaptionfont\raggedright\textbf{Alt text:} Above, w points to every state on a leftward chain ending at n. Lower-numbered states are isolated. Each numbered state makes a distinct proposition letter true. Below, the chain and the arrows from w extend to zero, and all proposition letters are false.}
\end{figure}

\subsection{Relationships among stabilization and convergence notions}
Finally, we will see the relationships among stabilization and convergence of models, pointed models, and truth. For the fixed-point criterion in Lemma~\ref{lem:iteration-properties}(\ref{item:iteration-fixed}) and stabilization by stage~$\omega$ for image-finite models in Lemma~\ref{lem:iteration-properties}(\ref{item:iteration-image-finite}), see \citet[Theorems~23(1) and~24(3)]{yamada2026Operators}, respectively.
\begin{lemma}\label{lem:iteration-properties}
  Fix $\varphi\in\mathcal L$ and a model $M=(W,\{R_i\}_{i\in G},V)$. The following hold over K.
  \begin{enumerate}
    \item\label{item:iteration-fixed}
    For every ordinal $\alpha$,
    \[
      M^\alpha=M^{\alpha+1}\iff M^\alpha\models E_G\varphi.
    \]
    If these conditions hold, then $M^\beta=M^\alpha$ for every $\beta\geq\alpha$. Moreover, there is always an ordinal $\rho$ such that $M^\rho=M^{\rho+1}$.
    \item\label{item:iteration-generated}
    For every $w\in W$,
    \[
      M,w\models C_G\varphi
      \iff U_\varphi(M_w)=M_w
      \iff (M^1)_w=M_w.
    \]
    If these conditions hold, then $(M^\beta)_w=M_w$ for every ordinal $\beta$. Updating also commutes with restriction to the initial generated submodel:
    \[
      U_\varphi^\beta(M_w)=M^\beta\!\upharpoonright W_w
      \qquad(\beta\in\mathrm{Ord}),
    \]
    where the right-hand side is the induced submodel on $W_w$.
    \item\label{item:iteration-logical}
    BPAL updates preserve pointed logical equivalence. If
    $((M^n,w))_{n<\omega}$ logically converges to a pointed model $(A,a)$, then
    \[
      (A,a)\equiv_{\mathcal L}(U_\varphi(A),a).
    \]
    \item\label{item:iteration-image-finite}
    If $M$ is image-finite, then
    \[
      (M^n,w)\to_{\mathcal L}(M^\omega,w)\quad(w\in W),
      \qquad M^\omega=M^{\omega+1}.
    \]
  \end{enumerate}
\end{lemma}
\begin{proof}
(1) The update deletes precisely those arrows whose targets falsify $\varphi$. This proves the displayed equivalence. The relations decrease at successor stages and are intersected at limit stages, so transfinite induction proves persistence of equality. For eventual stabilization, put
\[
  E=\{(i,u,v):i\in G,\ uR_iv\}.
\]
If equality failed at every stage, each successor step would remove a new element of $E$. Well-ordering $E$ and choosing the least element removed at each step would give an injection from an ordinal of cardinality greater than $|E|$ into $E$, a contradiction.

(2) The set $W_w$ is closed under all accessibility relations, and remains so after any number of updates. Truth of static formulas at its states is therefore preserved by restriction to $W_w$. Transfinite induction, using this fact at successor stages and intersection at limit stages, proves
$U_\varphi^\beta(M_w)=M^\beta\!\upharpoonright W_w$.
The targets of the arrows in $M_w$ are exactly the states positively reachable from $w$. Thus no arrow of $M_w$ is deleted iff $M,w\models C_G\varphi$.
If none is deleted, its generated submodel at $w$ is unchanged as well. Conversely, $(M^1)_w=M_w$ entails that all states and arrows of $M_w$ remain, so $U_\varphi(M_w)=M_w$.
Under these conditions, (1) applied to $M_w$, together with the restriction identity, shows that $(M^\beta)_w=M_w$ for every $\beta$.

(3) Define a static reduction $t_\varphi\colon\mathcal L\to\mathcal L$ by
\[
\begin{aligned}
  t_\varphi(p)&=p,\\
  t_\varphi(\neg\chi)&=\neg t_\varphi(\chi),\\
  t_\varphi(\chi\land\eta)&=t_\varphi(\chi)\land t_\varphi(\eta),\\
  t_\varphi(\Box_i\chi)&=\Box_i(\varphi\to t_\varphi(\chi)).
\end{aligned}
\]
Induction on $\chi$ gives
\[
  A,a\models t_\varphi(\chi)
  \iff U_\varphi(A),a\models\chi.
\]
Consequently, pointed logical equivalence is preserved by $U_\varphi$.
Now suppose $(M^n,w)\to_{\mathcal L}(A,a)$.
For each $\chi\in\mathcal L$, convergence applied to $t_\varphi(\chi)$ gives, for all sufficiently large $n$,
\[
  M^{n+1},w\models\chi
  \iff A,a\models t_\varphi(\chi)
  \iff U_\varphi(A),a\models\chi.
\]
Convergence applied to $\chi$ makes the same left-hand side eventually agree with $A,a\models\chi$. This proves the required logical equivalence.

(4) Fix $w\in W$ and $d<\omega$. Since $G$ is finite and $M$ is image-finite, the set of states reachable from $w$ by at most $d$ arrows in $M$ is finite. There are only finitely many arrows between these states. Each such arrow either belongs to $R_i^\omega$ or is deleted at some finite stage. Hence, from some finite stage onward, all these arrows agree with their intersections at $\omega$. Valuations never change, and later models have no new paths. It follows that the truth at $w$ of every formula of modal depth at most $d$ eventually agrees with its truth in $M^\omega$. In particular, $(M^n,w)\to_{\mathcal L}(M^\omega,w)$.

If $uR_i^\omega v$, the arrow survives every finite update, so $M^n,v\models\varphi$ for every $n<\omega$. Applying the convergence just proved at $v$ yields $M^\omega,v\models\varphi$. Thus $M^\omega\models E_G\varphi$, and (1) gives $M^\omega=M^{\omega+1}$.
\end{proof}
We now analyze stabilization and convergence of models.
\begin{theorem}[Stabilization and convergence of models]\label{thm:stabilization-convergence-models}
Let $M=(W,\{R_i\}_{i\in G},V)$ be a K-model and $\varphi\in\mathcal L$. Consider the following conditions.
\begin{enumerate}
  \item Truth stabilizes at each state for each formula:
  \[
    \forall w\in W\ \forall\psi\in\mathcal L\ \exists N\ \forall n\ge N,\qquad
    M^n,w\models\psi\iff M^N,w\models\psi.
  \]
  \item Truth stabilizes uniformly over formulas at each state:
  \[
    \forall w\in W\ \exists N\ \forall\psi\in\mathcal L\ \forall n\ge N,\qquad
    M^n,w\models\psi\iff M^N,w\models\psi.
  \]
  \item Truth stabilizes uniformly over states for each formula:
  \[
    \forall\psi\in\mathcal L\ \exists N\ \forall w\in W\ \forall n\ge N,\qquad
    M^n,w\models\psi\iff M^N,w\models\psi.
  \]
  \item Truth stabilizes uniformly over states and formulas:
  \[
    \exists N\ \forall w\in W\ \forall\psi\in\mathcal L\ \forall n\ge N,\qquad
    M^n,w\models\psi\iff M^N,w\models\psi.
  \]
  \item $\exists N,\ M^N\models E_G\varphi$.
  \item $\exists N,\ M^N=M^{N+1}$.
  \item $(M^n)_{n<\omega}$ finitely stabilizes:
  \[
    \exists N\ \forall n\ge N,\qquad M^n=M^N.
  \]
  \item For some model $B$ on $W$, $(M^n)_{n<\omega}$ logically converges to $B$ at every state:
  \[
    \exists B\text{ on }W\ \forall w\in W\ \forall\psi\in\mathcal L\ \exists N\ \forall n\ge N,\qquad
    M^n,w\models\psi\iff B,w\models\psi.
  \]
  \item For some model $B$ on $W$, $(M^n)_{n<\omega}$ logically converges to $B$ uniformly over states:
  \[
    \exists B\text{ on }W\ \forall\psi\in\mathcal L\ \exists N\ \forall n\ge N\ \forall w\in W,\qquad
    M^n,w\models\psi\iff B,w\models\psi.
  \]
\end{enumerate}
We then have
\[
  \begin{gathered}
    (3)\Leftrightarrow(4)\Leftrightarrow(5)\Leftrightarrow(6)\Leftrightarrow(7)\Leftrightarrow(9),\\
    (4)\Rightarrow(2)\Rightarrow(1),\qquad (9)\Rightarrow(8)\Rightarrow(1).
  \end{gathered}
\]
All four one-way implications are strict.
The transfinite versions of all nine conditions hold. Moreover, $(M^\alpha)_{\alpha\in\mathrm{Ord}}$ transfinitely stabilizes modulo $\cong$, $\sim_{\mathrm{tot}}$, and $\equiv_{\mathcal L}$.
\end{theorem}
\begin{proof}
Lemma~\ref{lem:iteration-properties}(\ref{item:iteration-fixed}) gives
$(5)\Leftrightarrow(6)\Leftrightarrow(7)$.
The implications $(7)\Rightarrow(4)\Rightarrow(3)$ and $(4)\Rightarrow(2)\Rightarrow(1)$ are immediate.
Suppose (3) holds, and take $\psi=\varphi$. There is an $N$ such that
\[
  \llbracket\varphi\rrbracket_{M^N}
  =\llbracket\varphi\rrbracket_{M^{N+1}}.
\]
The update rule therefore gives
\[
  R_i^{N+2}
  =R_i^{N+1}\cap\bigl(W\times\llbracket\varphi\rrbracket_{M^{N+1}}\bigr)
  =R_i^{N+1},
\]
since $R_i^{N+1}\subseteq W\times\llbracket\varphi\rrbracket_{M^N}$.
Thus $M^{N+1}=M^{N+2}$, proving (6).

If (7) holds for some $N$, then (9) holds with $B=M^N$.
To prove $(9)\Rightarrow(3)$, let $B$ witness (9) and fix $\psi\in\mathcal L$.
By Definition~{\hypersetup{linkcolor=.}\ref{def:model-logical-convergence}}, there is an $N$ such that $M^n$ and $B$ agree on $\psi$ at every state for all $n\ge N$.
Since this includes $n=N$, we have
\[
  M^n,w\models\psi\iff B,w\models\psi\iff M^N,w\models\psi
  \qquad(n\ge N,\ w\in W).
\]
This proves (3). The same argument, allowing $N$ to depend on both $w$ and $\psi$, proves $(8)\Rightarrow(1)$.
Finally, (9) implies (8) with the same $B$.

The model in Remark~\ref{rem:finite-isomorphism-limit-change} satisfies (2), but not (6), so $(4)\Rightarrow(2)$ is strict.
This model is image-finite, so Lemma~{\hypersetup{linkcolor=.}\ref{lem:iteration-properties}(\ref{item:iteration-image-finite})} gives (8) with $B=M^\omega$.
Since (9) is equivalent to (6), this model also shows that $(9)\Rightarrow(8)$ is strict.

For $(2)\Rightarrow(1)$, consider the model $A$ in Remark~\ref{rem:logical-convergence-without-stabilization}.
At its root $w$, each formula stabilizes, but there is no finite bound common to all formulas.
Each other state $j$ has no successors from stage $j$ onward, so all formulas stabilize there.
Thus (1) holds and (2) fails.

To see that (8) also fails in $A$, put $\chi:=\Diamond_i\top\land\neg\Diamond_i\Diamond_i\top$.
At each stage $n<\omega$, the only $i$-successor of $n+1$ is $n$, which has no $i$-successors.
Thus $A^n,n+1\models\chi$. Since $w$ has $n+1$ as an $i$-successor and hence has an $i$-path of length two,
\[
  A^n,w\models\Diamond_i\chi\qquad\text{and}\qquad A^n,w\not\models\chi.
\]
Each $j<\omega$ falsifies $\chi$ from stage $j$ onward.
Thus every state in $W$ eventually falsifies $\chi$.
If a model $B$ on $W$ witnessed (8), we would have $B,v\not\models\chi$ for every $v\in W$ and yet $B,w\models\Diamond_i\chi$, a contradiction.
Hence $(8)\Rightarrow(1)$ is strict.

For the transfinite case, Lemma~\ref{lem:iteration-properties}(\ref{item:iteration-fixed}) gives a stage $\rho$ such that $M^\beta=M^\rho$ for all $\beta\ge\rho$, with $M^\rho\models E_G\varphi$.
This witnesses all nine conditions, with $B=M^\rho$ in (8) and (9). Equality also implies isomorphism, total bisimilarity, and global logical equivalence, proving the last assertion.
\end{proof}
In short, when a model $M$ is fixed, (3)(4)~uniform truth stabilization over states and (9)~uniform logical convergence over states are equivalent to (5)~eventual mutual belief in $M$ and (6)(7)~model stabilization. These are strictly stronger than (2)~uniform truth stabilization over formulas at each state, which in turn is strictly stronger than (1)~truth stabilization for each formula at each state. They are also strictly stronger than (8)~statewise logical convergence, which is again strictly stronger than (1).
\begin{remark}[Finite stabilization modulo isomorphism need not persist at the limit stage $\omega$]\label{rem:finite-isomorphism-limit-change}

  Consider the single-agent case, and omit the agent subscript.
  For each $k<\omega$, let $P_k$ be the directed path with states $\{0,\ldots,k\}$ and arrows $jR(j-1)$ for $1\le j\le k$.
  Let $M$ be the disjoint union of countably infinitely many copies of each $P_k$, and let every proposition letter be false at every state.
  Explicitly, put
  \begin{equation*}
    \begin{gathered}
      W=\{(k,m,j)\in\omega^3:j\le k\},\qquad
      V(p)=\varnothing\quad(p\in\mathbf{Prop}),\\
      R=\{((k,m,j),(k,m,j-1)):k,m<\omega,\ 1\le j\le k\}.
    \end{gathered}
  \end{equation*}
  Announce $\varphi:=\Diamond\top$ repeatedly.
  An induction on $n<\omega$ gives
  \begin{equation*}
    R^n=\{((k,m,j),(k,m,j-1)):k,m<\omega,\ n<j\le k\}.
  \end{equation*}
  At each state of height \(j\), the complete theory stabilizes at stage \(j\), so every state has a finite stabilization bound, although no finite bound works for all states.
  Thus, at every finite stage, there are still countably infinitely many components isomorphic to each $P_k$, including $P_0$.
  Hence
  \begin{equation*}
    M^n\cong M\qquad(n<\omega).
  \end{equation*}
  On the other hand, every arrow is eventually deleted, so
  \begin{equation*}
    R^\omega=\bigcap_{n<\omega}R^n=\varnothing.
  \end{equation*}
  Consequently, $M^\omega\models\Box\bot$, whereas $M\not\models\Box\bot$, and therefore
  \begin{equation*}
    M^\omega\not\cong M,\qquad
    M^\omega\not\sim_{\mathrm{tot}}M,\qquad
    M^\omega\not\equiv M.
  \end{equation*}
  In particular, stabilization modulo isomorphism at all finite stages does not prevent a change of isomorphism class at the limit stage $\omega$.
\end{remark}

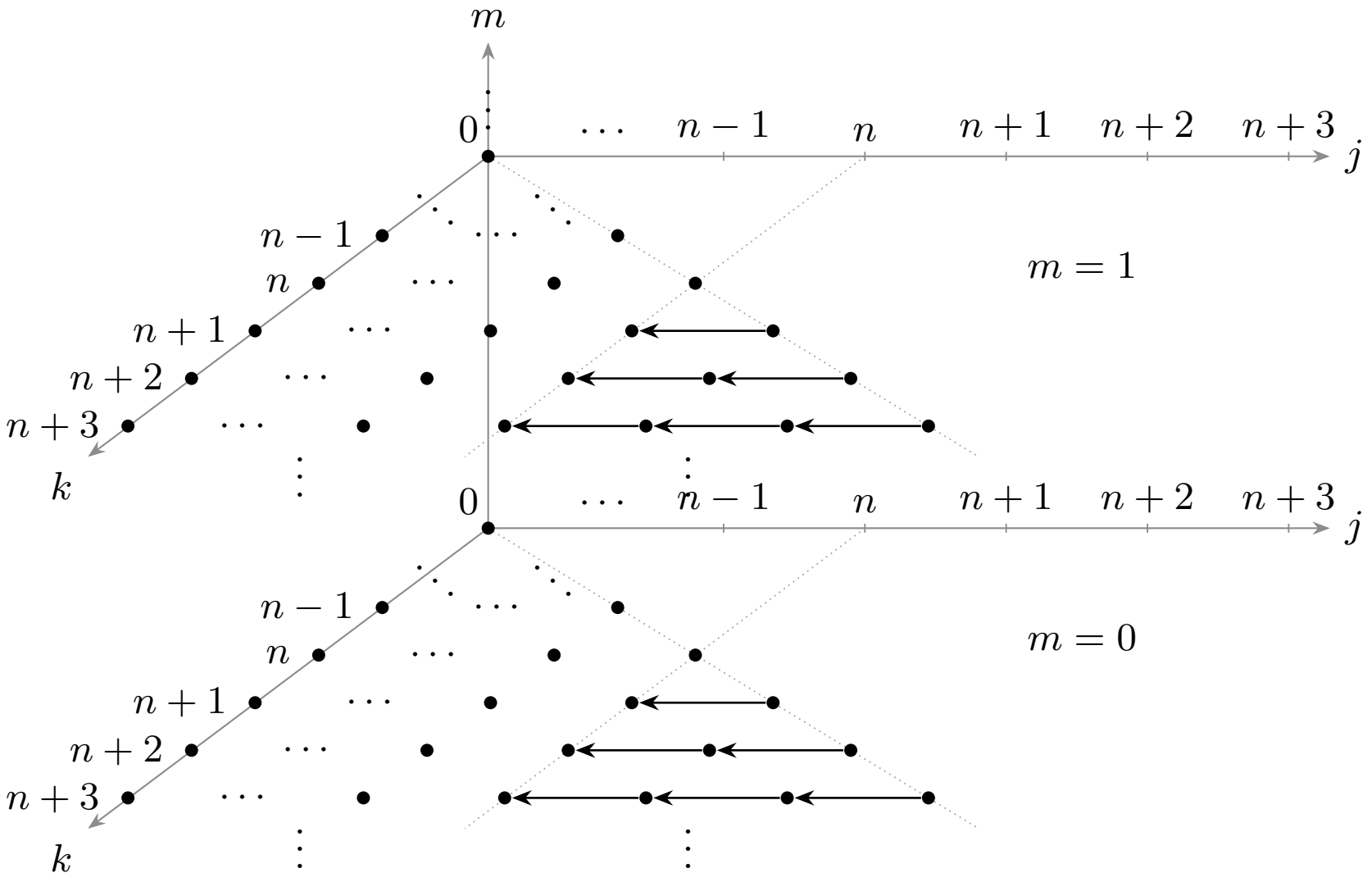
\begin{figure}[H]
  \centering
  \begin{tikzpicture}[
    x=0.95cm,y=0.8cm,
    font=\small,
    state/.style={circle,fill=black,inner sep=0pt,minimum size=3pt},
    access/.style={-{Stealth[length=4.5pt,width=3.5pt]},line width=0.5pt},
    axis/.style={-{Stealth[length=4pt,width=3pt]},black!45,line width=0.4pt},
    guide/.style={black!35,densely dotted,line width=0.35pt},
    index/.style={font=\scriptsize,inner sep=2pt}
  ]
    % Coordinates: j points right, k down-left, and m vertically up.
    % The gap between 0 and n-1 abbreviates the initial finite block.
    \draw[axis] (0,0) -- (0,4.9) node[above,text=black] {$m$};
    \node at (0,4.35) {$\vdots$};
    \foreach \copy/\height in {0/0,1/3.0} {
      \begin{scope}[yshift=\height cm]
        \draw[axis] (0,0) -- (7.15,0) node[right,text=black] {$j$};
        \draw[axis] (0,0) -- (-3.4,-3.03) node[below left,text=black] {$k$};
        \draw[guide] (0,0) -- (4.16625,-3.03);
        \draw[guide] (3.2,0) -- (-0.2,-3.03);
        \node[index,above left] at (0,0.05) {$0$};
        \node[anchor=west] at (4.45,-1.1) {$m=\copy$};
        \foreach \r/\u/\ki in {0/0/0,1/2/{n-1},2/3.2/n,3/4.4/{n+1},4/5.6/{n+2},5/6.8/{n+3}} {
          \foreach \c/\v in {0/0,1/2,2/3.2,3/4.4,4/5.6,5/6.8} {
            \ifnum\c>\r\relax\else
              \node[state] (s\copy-\r-\c) at ({\v-0.45*\u},{-0.4*\u}) {};
            \fi
          }
          \ifnum\r>0\relax
            \node[index,anchor=east] at ({-0.45*\u-0.16},{-0.4*\u}) {$\ki$};
            \node[index] at ({1-0.45*\u},{-0.4*\u}) {$\cdots$};
          \fi
          \ifnum\r>2\relax
            \foreach \c in {3,...,\r} {
              \pgfmathtruncatemacro{\previous}{\c-1}
              \draw[access] (s\copy-\r-\c) -- (s\copy-\r-\previous);
            }
          \fi
        }
        \foreach \v/\ji in {2/{n-1},3.2/n,4.4/{n+1},5.6/{n+2},6.8/{n+3}} {
          \draw[black!45,line width=0.35pt] (\v,-0.045) -- (\v,0.045);
          \node[index,above] at (\v,0.06) {$\ji$};
        }
        \node[index,above] at (1,0.06) {$\cdots$};
        \node[index] at (-0.45,-0.4) {$\ddots$};
        \node[index] at (0.55,-0.4) {$\ddots$};
        \node[index] at (-1.6,-3.1) {$\vdots$};
        \node[index] at (1.7,-3.1) {$\vdots$};
      \end{scope}
    }
  \end{tikzpicture}
  \caption{The $n$th updated model $M^n$ in Remark~\ref{rem:finite-isomorphism-limit-change}, shown schematically for $n\ge2$.}
  \label{fig:finite-isomorphism-updated-model}
  \parbox{\linewidth}{\figurecaptionfont\raggedright\textbf{Alt text:} In each of two stacked triangular arrays, row k contains states zero through k. Only states with index greater than n have outgoing arrows, each pointing one step to the left.}
\end{figure}

\begin{remark}[Finite stabilization modulo an equivalence relation does not imply finite stabilization modulo equality]
Finite stabilization modulo $\approx\in\{\cong,\sim_{\mathrm{tot}},\equiv_{\mathcal L}\}$, namely
\[
  \exists N\ \forall n\geq N,\qquad M^n\approx M^N,
\]
does not imply finite stabilization (namely Theorem~\ref{thm:stabilization-convergence-models} (7)).
Indeed, the model in Remark~\ref{rem:finite-isomorphism-limit-change} satisfies $M^n\cong M^0$ for every $n<\omega$, but $M^n\neq M^{n+1}$ for every $n<\omega$.

For a specified stage $\alpha$, however, each of the three relations above satisfies
\[
  M^\alpha=M^{\alpha+1}
  \iff
  \forall\beta\geq\alpha,\quad M^\beta\approx M^\alpha.
\]
The forward implication follows from Lemma~\ref{lem:iteration-properties}(\ref{item:iteration-fixed}).
For the converse, take $\rho\ge\alpha$ such that $M^\rho=M^{\rho+1}$.
Then $M^\rho\models E_G\varphi$. Each relation preserves global validity, so $M^\alpha\models E_G\varphi$, and the same lemma gives $M^\alpha=M^{\alpha+1}$.

In this fixed-stage equivalence, one cannot replace $\forall\beta\geq\alpha,\ M^\beta\approx M^\alpha$ with $M^\alpha\approx M^{\alpha+1}$.
In fact, in the single-agent model of Remark~\ref{rem:finite-isomorphism-limit-change}, $M^0\cong M^1$, whereas $M^\omega\models\Box\bot$ and $M^0\not\models\Box\bot$.
Hence $M^\omega\not\equiv_{\mathcal L}M^0$, which rules out all three replacements.
\end{remark}
We next analyze stabilization and convergence of pointed models. \hypertarget{note:pointed-equality}{Note that} stabilization of pointed models $(M,w)$ coincides with stabilization of models $M$ when both are taken modulo equality. Also, isomorphism, total bisimilarity, and bisimilarity between pointed models are structural notions as opposed to the logical notion of logical equivalence. Thus, we only consider stabilization of pointed models \emph{modulo logical equivalence} here.  
\begin{theorem}[Stabilization and convergence of pointed models modulo logical equivalence]\label{thm:stabilization-convergence-pointed}
  Let $M,w$ be a pointed model and $\varphi\in\mathcal L$. Consider the following conditions.
  \begin{enumerate}
    \item $((M^n,w))_{n<\omega}$ logically converges to some pointed model:
    \[
      \exists(A,a)\ \forall\psi\in\mathcal L\ \exists N\ \forall n\ge N,\qquad
      M^n,w\models\psi\iff A,a\models\psi.
    \]
    \item Truth stabilizes for each formula:
    \[
      \forall\psi\in\mathcal L\ \exists N\ \forall n\ge N,\qquad
      M^n,w\models\psi\iff M^N,w\models\psi.
    \]
    \item $((M^n,w))_{n<\omega}$ finitely stabilizes modulo $\equiv_{\mathcal L}$:
    \[
      \exists N\ \forall n\ge N,\qquad (M^n,w)\equiv_{\mathcal L}(M^N,w),
    \]
    or equivalently,
    \[
      \exists N\ \forall\psi\in\mathcal L\ \forall n\ge N,\qquad
      M^n,w\models\psi\iff M^N,w\models\psi.
    \]
    \item $\exists N,\ M^N,w\models C_G\varphi$.
    \item $\exists N\ \forall n\ge N,\ (M^n)_w=(M^N)_w$.
  \end{enumerate}
We then have
\[
  (4)\Leftrightarrow(5)\Rightarrow(3)\Rightarrow(2)\Leftrightarrow(1).
\]
Both one-way implications are strict.
If $M_w$ is image-finite, (3)--(5) are equivalent, and (1) and (2) always hold, with logical limit $(M^\omega,w)$.
The transfinite versions of all five conditions hold.
\end{theorem}

\begin{proof}
The implication $(1)\Rightarrow(2)$ follows from the definition of logical convergence.
For the converse, suppose (2) holds and put
\[
  T_\infty=\{\psi\in\mathcal L:\exists N\ \forall n\ge N,\ M^n,w\models\psi\}.
\]
For every $\psi$, exactly one of $\psi$ and $\neg\psi$ belongs to $T_\infty$.
Each finite subset of $T_\infty$ is satisfied at $(M^n,w)$ for all sufficiently large $n$.
By compactness of K, there is a pointed model $(A,a)$ satisfying $T_\infty$.
It follows that $(M^n,w)\to_{\mathcal L}(A,a)$, proving (1).

Lemma~\ref{lem:iteration-properties}(\ref{item:iteration-generated}), applied at a witnessing stage, gives $(4)\Leftrightarrow(5)$.
Equality of the generated submodels preserves every formula at $w$, so $(5)\Rightarrow(3)$; also, $(3)\Rightarrow(2)$ is immediate.
The model $A$ in Remark~\ref{rem:logical-convergence-without-stabilization} shows that $(3)\Rightarrow(2)$ is strict.
To see that $(5)\Rightarrow(3)$ is strict, use the model $M$ in the same remark, where all proposition letters are false, and announce $\varphi=\Diamond_i\top$.
For each $n$, the map $w\mapsto w$, $k\mapsto k-n$ for $k\ge n$ is an isomorphism from $(M^n)_w$ onto $M_w$, so (3) holds with $N=0$.
At every stage $n$, the root has a successor $n$ with no successors of its own, so $M^n,w\not\models C_G\varphi$.
Thus (4) and (5) fail.

Now assume that $M_w$ is image-finite.
Lemma~\ref{lem:iteration-properties}(\ref{item:iteration-image-finite}), applied to $M_w$, and the restriction identity in part~(\ref{item:iteration-generated}) give
\[
  (M^n,w)\to_{\mathcal L}(M^\omega,w).
\]
This proves (1) and (2).
The restricted model $M^\omega\!\upharpoonright W_w$ is fixed, so $M^\omega,w\models C_G\varphi$.
If (3) holds, choose a witnessing $N$. The two logical limits agree on every formula, giving
$(M^N,w)\equiv_{\mathcal L}(M^\omega,w)$.
Put $E_G^1\varphi:=E_G\varphi$ and
$E_G^{k+1}\varphi:=E_G(E_G^k\varphi)$.
For every pointed model $A,a$,
\[
  A,a\models C_G\varphi
  \iff A,a\models E_G^k\varphi\ \text{for every }k\geq1.
\]
Each $E_G^k\varphi$ is a finite formula of $\mathcal L$.
Transferring these formulas from $(M^\omega,w)$ to $(M^N,w)$ yields (4).

Finally, choose $\rho$ such that $M^\rho=M^{\rho+1}$, using Lemma~\ref{lem:iteration-properties}(\ref{item:iteration-fixed}).
Then $M^\beta=M^\rho$ for all $\beta\ge\rho$, and $M^\rho,w\models C_G\varphi$ by part~(\ref{item:iteration-generated}) of the same lemma.
Thus all five transfinite conditions hold, with logical limit $(M^\rho,w)$.
\end{proof}

In short, when a pointed model $M,w$ is fixed, (4)(5)~eventual common belief at $M,w$ is the strongest, followed by (3)~finite stabilization modulo logical equivalence, which further implies the two equivalent conditions of (1)~logical convergence and (2)~truth stabilization for each formula. We will again consider logical convergence in Theorem~\ref{thm:logical-convergence-belief} in Section~\ref{sec:stabilization-knowledge-belief-possibility}.

We next consider stabilization of the truth of a single fixed formula $\psi$ under iterated announcements of $\varphi$. Note that when a formula $\psi$ is fixed, we have three possible dependency combinations for $M$ and $w$.
\begin{theorem}[Truth stabilization of a single fixed formula]\label{thm:truth-stabilization-single}
Fix \(\varphi,\psi\in\mathcal L\). Consider the following conditions.
\begin{enumerate}
  \item Uniform truth stabilization of $\psi$ over pointed models: \[\exists N\ \forall(M,w)\ \forall n\ge N,\quad
  \sigma_n^{M,w}(\psi;\varphi)=\sigma_N^{M,w}(\psi;\varphi).\]
  \item Model-wise truth stabilization of $\psi$: \[\forall M\ \exists N\ \forall w\in M\ \forall n\ge N,\quad
  \sigma_n^{M,w}(\psi;\varphi)=\sigma_N^{M,w}(\psi;\varphi).\]  \item Pointwise truth stabilization of $\psi$: \[\forall(M,w)\ \exists N\ \forall n\ge N,\quad
  \sigma_n^{M,w}(\psi;\varphi)=\sigma_N^{M,w}(\psi;\varphi).\]
\end{enumerate}
We then have \((1)\Leftrightarrow(2)\Rightarrow(3)\).
In the transfinite case, we have 
\((1)\Rightarrow(2)\Leftrightarrow(3)\), with (2) and (3) holding for every pair \(\varphi,\psi\).
In both cases the one-way implication is strict.
\end{theorem}
\begin{proof}
The implications \((1)\Rightarrow(2)\Rightarrow(3)\) follow from the quantifiers in both cases.

For the finite converse \((2)\Rightarrow(1)\), suppose (1) fails. For each \(k<\omega\), choose
\((A_k,a_k)\) and \(n_k\ge k\) such that
\(\sigma_{n_k}^{A_k,a_k}\ne\sigma_k^{A_k,a_k}\). Form the disjoint union
\(D=\bigsqcup_{k<\omega}A_k\). Static truth is evaluated within each component,
so induction on \(n\) gives \(D^n=\bigsqcup_{k<\omega}A_k^n\).
Each candidate bound \(k\) thus fails at the copy of \(a_k\) in \(D\), contradicting (2).

For the strictness of $(2)\Rightarrow (3)$, fix \(i\in G\) and take \(\varphi=\psi=\Diamond_i\top\).
In every model the \(i\)-successor set of each state decreases along the iteration,
so the truth value at that state can change at most once. This proves finite (3).
In the disjoint union of finite paths from Remark~\ref{rem:finite-isomorphism-limit-change},
use \(i\) for the path relation and take all other relations to be empty.
At a point of height \(j\), \(\Diamond_i\top\) holds at stage \(n\) exactly when \(n<j\).
Its least finite bound is therefore \(j\). The heights are unbounded in this one model, so finite (2) fails.

For the transfinite case, Lemma~\ref{lem:iteration-properties}(\ref{item:iteration-fixed})
gives an ordinal \(\rho\) for each model \(M\) such that \(M^\beta=M^\rho\) for all \(\beta\ge\rho\).
That ordinal witnesses (2) for every \(\psi\), hence also (3).
To see that (1) can fail, keep \(\varphi=\psi=\Diamond_i\top\).
Given any candidate ordinal \(\alpha\), take \(W=\{x\in\mathrm{Ord}:x\le\alpha+1\}\),
put \(xR_i y\) iff \(y<x\), and take all other relations to be empty.
For every ordinal \(\beta\),
\[
  R_i^\beta=\{(x,y)\in W^2:\beta\le y<x\}.
\]
Indeed, the formula for \(\beta=0\) defines \(R_i\). If it holds at \(\beta\), a state \(y\)
satisfies \(\Diamond_i\top\) exactly when \(\beta<y\), which gives the formula for \(\beta+1\).
At a limit stage it follows by intersection. Thus at \(x=\alpha+1\) the formula is true
at stage \(\alpha\) and false at stage \(\alpha+1\). No ordinal works for all pointed models.
\end{proof}

We next analyze truth stabilization of formulas. Note that we have six possible dependence combinations for $M$, $w$, and $\psi$. The equivalence of conditions~(\ref{item:truth-uniform-models}) and~(\ref{item:individual-models}) in Theorem~\ref{thm:truth-stabilization-formulas} was proved by \citet[Theorem~25, parts~(1) and~(2)]{yamada2026Operators}.
\begin{theorem}[Truth stabilization of formulas]\label{thm:truth-stabilization-formulas}
  Fix \(\varphi\in\mathcal L\). The following are equivalent.
  \begin{enumerate}
    \item\label{item:truth-pointwise} Pointwise finite truth stabilization for each pointed model and formula.
    \[
      \forall(M,w)\ \forall\psi\ \exists N\ \forall n\geq N,\qquad
      \sigma_n^{M,w}(\psi;\varphi)=\sigma_N^{M,w}(\psi;\varphi).
    \]
    \item\label{item:truth-pointed} Finite truth stabilization uniform over formulas at each pointed model.
    \[
      \forall(M,w)\ \exists N\ \forall\psi\ \forall n\geq N,\qquad
      \sigma_n^{M,w}(\psi;\varphi)=\sigma_N^{M,w}(\psi;\varphi).
    \]
    \item\label{item:truth-states} Finite truth stabilization uniform over states for each model and formula.
    \[
      \forall M\ \forall\psi\ \exists N\ \forall w\in W_M\ \forall n\geq N,\qquad
      \sigma_n^{M,w}(\psi;\varphi)=\sigma_N^{M,w}(\psi;\varphi).
    \]
    \item\label{item:truth-model} Finite truth stabilization uniform over states and formulas in each model.
    \[
      \forall M\ \exists N\ \forall w\in W_M\ \forall\psi\ \forall n\geq N,\qquad
      \sigma_n^{M,w}(\psi;\varphi)=\sigma_N^{M,w}(\psi;\varphi).
    \]
    \item\label{item:truth-formula} Uniform finite stabilization over pointed models.
    \[
      \forall\psi\ \exists N\ \forall(M,w)\ \forall n\geq N,\qquad
      \sigma_n^{M,w}(\psi;\varphi)=\sigma_N^{M,w}(\psi;\varphi).
    \]
    \item\label{item:truth-uniform} Uniform finite stabilization over formulas and pointed models.
    \[
      \exists N\ \forall\psi\ \forall(M,w)\ \forall n\geq N,\qquad
      \sigma_n^{M,w}(\psi;\varphi)=\sigma_N^{M,w}(\psi;\varphi).
    \]
    \item\label{item:truth-uniform-models} Uniform finite model stabilization.
    \[
      \exists N\ \forall M,\qquad M^N=M^{N+1}.
    \]
    \item\label{item:individual-models} Finite stabilization of each model.
    \[
      \forall M\ \exists N,\qquad M^N=M^{N+1}.
    \]
  \end{enumerate}
  In the transfinite case,
  (\ref{item:truth-formula})--(\ref{item:truth-uniform-models}) are equivalent.
  The transfinite versions of (\ref{item:truth-pointwise})--(\ref{item:truth-model}) and
  (\ref{item:individual-models}) hold for every \(\varphi\in\mathcal L\).
\end{theorem}
\begin{proof}
In the finite case, (\ref{item:truth-model}) and (\ref{item:individual-models}) are equivalent by Theorem~\ref{thm:stabilization-convergence-models}.
Condition (\ref{item:truth-uniform-models}) implies all six truth conditions, since every model is then constant from stage \(N\) onward.
Each of the six conditions implies (\ref{item:truth-pointwise}). We prove that (\ref{item:truth-pointwise}) implies (\ref{item:truth-uniform-models}) by contraposition.

Suppose there is no uniform finite model stabilization bound. For each even \(m<\omega\), choose a model \(A_m\) in which the update from stage \(m\) to \(m+1\) deletes an arrow, and let \(v_m\) be its target. Since that arrow survived every earlier update, the BPAL update rule gives
\[
  A_m^k,v_m\models\varphi\quad(k<m),\qquad
  A_m^m,v_m\not\models\varphi .
\]
Take the disjoint union of the \(A_m\), add a fresh state \(r\), and fix an agent \(i\in G\). Let all proposition letters be false at \(r\), give \(r\) an \(i\)-arrow to each \(v_m\), and add no other arrows. This is a K-model \(A\). Every successor of a state in \(A_m\) remains in \(A_m\), so induction on the updates shows that \(A^n\) restricted to this component is \(A_m^n\) for every \(n<\omega\).

It follows that the \(i\)-successors of \(r\) at stage \(n\) are exactly the \(v_m\) with \(m\) even and \(m\ge n\). If \(n\) is even, \(v_n\) is a successor falsifying \(\varphi\). If \(n\) is odd, every such \(m\) exceeds \(n\), so all these successors satisfy \(\varphi\). Hence
\[
  A^n,r\models\Box_i\varphi\quad\Longleftrightarrow\quad n\text{ is odd}.
\]
Thus the truth of \(\Box_i\varphi\) at \((A,r)\) fails to stabilize at any finite stage, contradicting (\ref{item:truth-pointwise}).

For the transfinite versions, (\ref{item:truth-uniform-models}) implies (\ref{item:truth-uniform}) by persistence of model stabilization, and (\ref{item:truth-uniform}) implies (\ref{item:truth-formula}).
Assume the transfinite version of (\ref{item:truth-formula}) and take \(\psi=\varphi\).
There is a common ordinal \(\alpha\) such that
\(\llbracket\varphi\rrbracket_{M^\alpha}=\llbracket\varphi\rrbracket_{M^{\alpha+1}}\) for every \(M\).
The update at stage \(\alpha+1\) therefore restricts the remaining arrows to the same target set as the update at stage \(\alpha\).
Hence \(M^{\alpha+1}=M^{\alpha+2}\) for all \(M\), proving the transfinite version of (\ref{item:truth-uniform-models}).
Finally, by Lemma~\ref{lem:iteration-properties}(\ref{item:iteration-fixed}), each \(M\) has a stage \(\rho_M\) from which its orbit is constant.
Taking \(\alpha=\rho_M\) witnesses the transfinite versions of (\ref{item:truth-pointwise})--(\ref{item:truth-model}) and (\ref{item:individual-models}).
\end{proof}

\begin{figure}[H]
  \centering
  \begin{tikzpicture}[
    x=1cm,y=1cm,
    font=\small,
    component/.style={ellipse,draw=black!65,line width=0.4pt,
      minimum width=0.80cm,minimum height=0.78cm,inner sep=0pt},
    state/.style={circle,fill=black,inner sep=0pt,minimum size=3pt},
    access/.style={-{Stealth[length=4.5pt,width=3.5pt]},line width=0.45pt}
  ]
    \foreach \panel/\shift/\parity in {0/0/even,1/6.3/odd} {
      \begin{scope}[xshift=\shift cm]
        \node at (2.35,1.85) {$A^n$ ($n$ \parity)};
        \node[state,label=above:$r$] (r\panel) at (2.2,1.3) {};
        % Earlier components remain, but their arrows from r have disappeared.
        \foreach \index/\x in {0/0,2/0.95} {
          \node[component] at (\x,0) {};
          \node[state] at (\x,0.13) {};
          \node at (\x,-0.14) {$v_{\index}$};
          \node at (\x,-0.62) {$A_{\index}^n$};
        }
        \node at (1.58,0) {$\cdots$};
        \ifnum\panel=0\relax
          \def\indices{n,n+2,n+4}
        \else
          \def\indices{n+1,n+3,n+5}
        \fi
        \foreach \index [count=\column from 0] in \indices {
          \pgfmathsetmacro{\x}{2.2+1.1*\column}
          \node[component] at (\x,0) {};
          \node[state] (v\panel-\column) at (\x,0.13) {};
          \node at (\x,-0.14) {$v_{\index}$};
          \node at (\x,-0.62) {$A_{\index}^n$};
          \def\truth{\varphi}
          \ifnum\panel=0\relax
            \ifnum\column=0\relax\def\truth{\neg\varphi}\fi
          \fi
          \node at (\x,-1.02) {$\truth$};
          \ifnum\column=0\relax
            \draw[access] (r\panel) -- node[left] {$i$} (v\panel-\column);
          \else
            \draw[access] (r\panel) -- (v\panel-\column);
          \fi
        }
        \node at (5.10,0) {$\cdots$};
      \end{scope}
    }
  \end{tikzpicture}
  \caption{The model $A^n$ from the proof of Theorem~\ref{thm:truth-stabilization-formulas} at even and odd stages, shown schematically for $n\ge4$.}
  \label{fig:truth-stabilization-oscillation}
  \parbox{\linewidth}{\figurecaptionfont\raggedright\textbf{Alt text:} Arrows from r lead to one state in each component whose index is even and at least n. At even stages, only the first of these successors falsifies phi. At odd stages, all satisfy phi.}
\end{figure}
In short, when nothing is fixed (except for the announcement formula), (1)--(6)~all six truth stabilization conditions become equivalent and these are also equivalent to (7)(8)~model stabilization. In particular, truth stabilization of formulas in the multi-agent epistemic logic suffices to force the stabilization of models. This is much simpler than Theorem~\ref{thm:truth-stabilization-single}, where the evaluated formula $\psi$ is fixed. In Theorem~\ref{thm:stabilization-turh-belief-possibility} in Section~\ref{sec:stabilization-knowledge-belief-possibility}, we will see further equivalent conditions for the above theorem.
\section{Stabilization and convergence of knowledge, belief, and possibility}\label{sec:stabilization-knowledge-belief-possibility}
In this section, we analyze stabilization and convergence of knowledge, belief, and possibility, as well as knowing whether and ignorance \citep{fanWangVanDitmarsch2015,fine2018,vanDerHoekLomuscio2004}.
\begin{definition}\label{def:belief-set}
  For a model $M=(W,\{R_i\}_{i\in G}, V)$, $w\in W$, $\varphi\in\mathcal{L}$, and ordinal $\alpha$, let
  \begin{align*}
  T^\alpha(w)&=\operatorname{Th}(M|^\alpha\varphi,w)\\
  &=\{\psi\in\mathcal{L}\colon M|^\alpha\varphi,w\models\psi\},\\
  B_i^\alpha(w)&=\{\psi\in\mathcal{L}\colon M|^\alpha\varphi,w\models\Box_i\psi\}\\
  D_i^\alpha(w)&=\{\psi\in\mathcal{L}\colon M|^\alpha\varphi,w\models\Diamond_i\psi\},\\
  K_i^\alpha(w)&=B_i^\alpha(w)\cap T^\alpha(w)\\
  &=\{\psi\in\mathcal{L}\colon M|^\alpha\varphi,w\models\Box_i\psi\land\psi\}.
  \end{align*}
  Write $W_i\psi:=\Box_i\psi\lor\Box_i\neg\psi$ for knowing whether $\psi$, and $I_i\psi:=\neg W_i\psi$ for ignorance about $\psi$. Let
  \begin{align*}
    W_i^\alpha(w)&=\{\psi\in\mathcal L\colon M^\alpha,w\models W_i\psi\},\\
    I_i^\alpha(w)&=\{\psi\in\mathcal L\colon M^\alpha,w\models I_i\psi\}
                  =\mathcal L\setminus W_i^\alpha(w).
  \end{align*}
\end{definition}
\begin{definition}
  Let $(S_n)_{n<\omega}$ be a sequence of sets of formulas and $S$ be a set of formulas. We say that $(S_n)_{n<\omega}$ \emph{logically converges} to $S$ (written $S_n\rightarrow_{\mathcal{L}} S$) iff
  \[
  \forall\psi\in\mathcal{L}\ \exists N\ \forall n\geq N\quad (\psi\in S_n\iff \psi\in S).
  \]
  Also, $(S_n)_{n<\omega}$ \emph{finitely stabilizes} iff $\exists N<\omega\ \forall n\geq N, \quad S_n=S_N$. The transfinite versions are defined analogously.
\end{definition}
We use \emph{knowledge} for true belief, leaving open whether true belief suffices for knowledge. Following common usage, we call $\Box_i\psi\lor\Box_i\neg\psi$ \emph{knowing whether} $\psi$, even though the agent may be mistaken.

Note that the logical convergence of a sequence of sets of formulas is an extension of the logical convergence of a sequence of pointed models in Definition~\ref{def:pointed-model-convergence}. In fact, for a sequence $(M_n,w)_{n<\omega}$ of pointed models and a pointed model $(M,w)$, let $S_n=\operatorname{Th}(M_n,w)$, $S=\operatorname{Th}(M,w)$. Then, $((M_n,w))_{n<\omega}$ logically converges to $(M,w)$ iff $(S_n)_{n<\omega}$ logically converges to $S$.

We now consider logical convergence of pointed models and the six sets defined in Definition~\ref{def:belief-set}. For any pointed model $(A,a)$ and $X\in\{B,D,K,W,I\}$, write $X_i(A,a)$ for the set $X_i^0(a)$ evaluated in $A$. 

\begin{theorem}[Logical convergence]\label{thm:logical-convergence-belief}
  Let $\varphi\in\mathcal L$ and $(M,w)$ be a pointed model. Consider the following conditions.
  \begin{enumerate}
    \item $\exists(A,a)\quad ((M^n,w))_{n<\omega}\to_{\mathcal L}(A,a)$.
    \item $\exists(A,a)\ \forall i\in G,\quad B_i^n(w)\to_{\mathcal L}B_i(A,a)$.
    \item $\exists(A,a)\ \forall i\in G,\quad D_i^n(w)\to_{\mathcal L}D_i(A,a)$.
    \item $\exists(A,a)\ \forall i\in G,\quad K_i^n(w)\to_{\mathcal L}K_i(A,a)$.
    \item $\exists(A,a)\ \forall i\in G,\quad W_i^n(w)\to_{\mathcal L}W_i(A,a)$.
    \item $\exists(A,a)\ \forall i\in G,\quad I_i^n(w)\to_{\mathcal L}I_i(A,a)$.
  \end{enumerate}
  Then $(1)\Leftrightarrow(2)\Leftrightarrow(3)\Leftrightarrow(4)\Rightarrow(5)\Leftrightarrow(6)$.
  The implication $(4)\Rightarrow(5)$ is strict.
  If $M_w$ is image-finite, all the above conditions always hold with $(A,a)=(M^\omega,w)$.
  In the transfinite case, all the above conditions always hold.
\end{theorem}
\begin{proof}
A witness for (1) also witnesses (2)--(6), by applying logical convergence to the formulas defining each set. Duality gives $(2)\Leftrightarrow(3)$, and taking complements gives $(5)\Leftrightarrow(6)$.

Under (2), the truth of every $\Box_i\chi$ at $(M^n,w)$ eventually stabilizes. Atoms keep their values at $w$, and Boolean connectives preserve eventual stabilization. Thus the truth of every formula stabilizes. By the equivalence of (1) and (2) in Theorem~\ref{thm:stabilization-convergence-pointed}, a pointed K-model realizes the eventual theory. This witnesses (1) here. Its point agrees with $w$ on all atoms, even if the witness for (2) has a different atomic valuation.

For (4), put $k_i\chi:=\chi\land\Box_i\chi$. On every frame,
\[
  \Box_i\chi\quad\longleftrightarrow\quad
  k_i\chi\ \lor\ \bigl(\neg\chi\land k_i(\chi\lor\Box_i\chi)\bigr).
\]
When $\chi$ is true at the point, this follows from the definition of $k_i$. When $\chi$ is false there, the truth of $k_i(\chi\lor\Box_i\chi)$ entails $\Box_i\chi$ at the point. Conversely, if $\Box_i\chi$ holds, $\chi\lor\Box_i\chi$ holds both there and at every $i$-successor. Under (4) the truth of $k_i\eta$ stabilizes for each $\eta$. In the induction step for $\Box_i\chi$, use the induction hypothesis for $\chi$ and (4) for the two $k_i$-formulas in the display. The atomic and Boolean cases are as above. Theorem~\ref{thm:stabilization-convergence-pointed} again gives (1).

To see that $(4)\Rightarrow(5)$ is strict, fix $i\in G$ and announce $\varphi=\Diamond_i\top$.
Let $M$ have states $w,c$ and $u_h$ for $h<\omega$, with all proposition letters false.
The only arrows are
\[
  wR_i c,\qquad cR_i u_{2h},\qquad u_{h+1}R_i u_h\qquad(h<\omega).
\]
Each update deletes the arrows into states with no $i$-successors.
On the chain, this removes the arrow into $u_0$ first, then the arrow into $u_1$, and so on.
Thus $M^n,u_h\models\varphi$ iff $h>n$, and the $i$-successors of $c$ at stage $n$ are exactly the $u_h$ with $h$ even and $h\ge n$.
Since $c$ always has an $i$-successor, the arrow from $w$ to $c$ persists.
Figure~\ref{fig:knowing-whether-counterexample} shows $M^n$ for even and odd $n$.

At every finite stage, $w$ has at most one successor for each agent, so $W_j^n(w)=\mathcal L$ for every $j\in G$.
Hence $(M,w)$ witnesses (5).
Now put $\psi=\Box_i\varphi$. At $w$, $\psi$ always holds because $c$ always satisfies $\varphi$.
At $c$, $\psi$ fails exactly when $u_n$ is a successor, that is, when $n$ is even.
It follows that
\[
  \psi\in K_i^n(w)\quad\Longleftrightarrow\quad M^n,c\models\psi
  \quad\Longleftrightarrow\quad n\text{ is odd}.
\]
Thus membership of $\psi$ in $K_i^n(w)$ never stabilizes, so (4) fails.

If $M_w$ is image-finite, Theorem~\ref{thm:stabilization-convergence-pointed} gives (1) with witness $(M^\omega,w)$. By the first paragraph of this proof, the same pointed model witnesses (2)--(6).

For the transfinite case, Lemma~\ref{lem:iteration-properties}(\ref{item:iteration-fixed}) gives an ordinal $\rho_M$ such that $M^\beta=M^{\rho_M}$ for all $\beta\ge\rho_M$. Hence the full transfinite orbit logically converges to $(M^{\rho_M},w)$. Moreover, for every $X\in\{B,D,K,W,I\}$ and $i\in G$,
\[
  X_i^\beta(w)=X_i(M^{\rho_M},w)\qquad(\beta\ge\rho_M).
\]
Thus $(M^{\rho_M},w)$ witnesses the transfinite versions of all six conditions.
\end{proof}

\begin{figure}[H]
  \centering
  \begin{tikzpicture}[
    x=1cm,y=1cm,
    font=\small,
    state/.style={circle,fill=black,inner sep=0pt,minimum size=3pt},
    access/.style={-{Stealth[length=4.5pt,width=3.5pt]},line width=0.45pt},
    annotation/.style={inner sep=0pt}
  ]
    \foreach \parity/\shift/\offset in {even/0/0,odd/6.5/1} {
      \begin{scope}[xshift=\shift cm]
        \node at (2.82,1.92) {$M^n$ ($n$ \parity)};
        \node[state,label=above:$w$] (w) at (0,1.22) {};
        \node[state,label=above:$c$] (c) at (2.58,1.22) {};
        \draw[access] (w) -- node[above] {$i$} (c);

        % The states preceding u_n are isolated.
        \node[state] at (0,0) {};
        \node[annotation] at (0,-0.27) {$u_0$};
        \node[annotation] at (0,-0.64) {$\neg\varphi$};
        \node[annotation] at (0.47,0) {$\cdots$};

        % The remaining chain ends at u_n in both panels.
        \foreach \index [count=\step from 0] in {n,n+1,n+2,n+3,n+4,n+5} {
          \pgfmathsetmacro{\x}{0.94+0.82*\step}
          \node[state] (u\step) at (\x,0) {};
          \node[annotation] at (\x,-0.27) {$u_{\index}$};
          \ifnum\step=0\relax
            \node[annotation] at (\x,-0.64) {$\neg\varphi$};
          \else
            \node[annotation] at (\x,-0.64) {$\varphi$};
            \pgfmathtruncatemacro{\previous}{\step-1}
            \draw[access] (u\step) -- (u\previous);
          \fi
        }
        \draw[access] (5.47,0) -- (u5);
        \node[annotation] at (5.72,0) {$\cdots$};

        % Only even indices are accessible from c.
        \foreach \pair in {0,1,2} {
          \pgfmathtruncatemacro{\target}{2*\pair+\offset}
          \draw[access] (c) -- (u\target.north);
        }
      \end{scope}
    }
  \end{tikzpicture}
  \caption{The model $M^n$ from the proof of Theorem~\ref{thm:logical-convergence-belief} at even and odd stages, shown schematically for $n\ge2$.}
  \label{fig:knowing-whether-counterexample}
  \parbox{\linewidth}{\figurecaptionfont\raggedright\textbf{Alt text:} State w points to c, which points to every even-indexed state on the remaining chain. On this chain, phi is false only at the left endpoint, which receives an arrow from c exactly at even stages.}
\end{figure}

In short, logical convergence of pointed models is equivalent to that of belief, possibility, and knowledge, which further imply logical convergence of knowing whether and ignorance. The converse, however, does not hold because the information captured by knowing whether is insufficient to rule out oscillations in belief. An agent may alternate indefinitely between believing a formula and believing its negation while always knowing whether the formula holds.

We next analyze stabilization of truth, belief, knowledge, and possibility, as well as knowing whether and ignorance.

\begin{theorem}[Stabilization of truth, belief, possibility, knowledge, knowing whether, and ignorance]\label{thm:stabilization-turh-belief-possibility}
  Let $\varphi\in\mathcal{L}$ and $i\in G$. The following are equivalent.
  \begin{enumerate}
    \item $\forall (M,w)\ \exists N\ \forall n\geq N,\quad T^n(w)=T^N(w)$.
    \item $\forall (M,w)\ \exists N\ \forall n\geq N,\quad B_i^n(w)=B_i^N(w)$.
\item $\forall (M,w)\ \exists N\ \forall n\geq N,\quad D_i^n(w)=D_i^N(w)$.
\item $\forall (M,w)\ \exists N\ \forall n\geq N,\quad K_i^n(w)=K_i^N(w)$.
    \item $\forall (M,w)\ \exists N\ \forall n\geq N,\quad W_i^n(w)=W_i^N(w)$.
    \item $\forall (M,w)\ \exists N\ \forall n\geq N,\quad I_i^n(w)=I_i^N(w)$.
    \item $\forall (M,w)\ \exists N\ \forall n\geq N,\quad \varphi\in B_i^n(w)\iff \varphi\in B_i^N(w)$.
    \item $\forall (M,w)\ \exists N\ \forall n\geq N,\quad \lnot\varphi\in D_i^n(w)\iff \lnot\varphi\in D_i^N(w)$.
    \item $\forall (M,w)\ \exists N\ \forall n\geq N,\quad \varphi\in W_i^n(w)\iff\varphi\in W_i^N(w)$.
    \item $\forall (M,w)\ \exists N\ \forall n\geq N,\quad \varphi\in I_i^n(w)\iff\varphi\in I_i^N(w)$.
    \item \[\forall(M,w)\quad
\left[\forall n<\omega,\ R_i^n(w)\ne\varnothing\right]
\ \Longrightarrow\
R_i^\omega(w)\ne\varnothing.\]
    \item For every nonzero limit ordinal $\lambda$,
\[\forall(M,w)\quad
\left[\forall\beta<\lambda,\ R_i^\beta(w)\ne\varnothing\right]
\ \Longrightarrow\
R_i^\lambda(w)\ne\varnothing.\]
  \end{enumerate}
  
  Furthermore, the above conditions imply 
  \begin{enumerate}[label=(\arabic*), start=13]
  \item $\forall (M,w)\ \exists N\ \forall n\geq N,\quad \varphi\in K_i^n(w)\iff \varphi\in K_i^N(w)$
  \end{enumerate}
  but the converse does not hold.
  Also, 
  \[\forall (M,w)\ \exists N\ \forall n\geq N,\quad \varphi\in D_i^n(w)\iff \varphi\in D_i^N(w)
  \] always holds.
  The transfinite versions of (1)--(10) and (13) hold for every $\varphi\in\mathcal L$.
\end{theorem}
\begin{proof}
Write (U) for the existence of $N<\omega$ such that $M^N=M^{N+1}$ for every initial K-model $M$. Under (U), Lemma~\ref{lem:iteration-properties}(\ref{item:iteration-fixed}) gives $M^\beta=M^N$ for every model $M$ and ordinal $\beta\ge N$, so (1)--(10) hold. To prove (12), fix a nonzero limit ordinal $\lambda$ and a pointed model $(M,w)$ such that $R_i^\beta(w)\ne\varnothing$ for every $\beta<\lambda$. Since $N<\lambda$, we have $R_i^\lambda(w)=R_i^N(w)\ne\varnothing$. Thus (12) holds, and (12) implies (11) by taking $\lambda=\omega$.

Suppose (U) fails. Use the model $A$ and root $r$ from the proof of Theorem~\ref{thm:truth-stabilization-formulas}, taking the fixed agent $i$ for the new arrows. At stage $n$ the $i$-successors of $r$ are precisely the states $v_m$ with $m$ even and $m\ge n$, and
\[
  A^n,r\models\Box_i\varphi \quad\Longleftrightarrow\quad n\text{ is odd}.
\]
Thus (1), (2), and (7) fail. Duality gives $\neg\varphi\in D_i^n(r)$ exactly at the even stages, so (3) and (8) fail as well. To test (4), choose a letter $q$ absent from $\varphi$ and make it true exactly at $r$. This preserves the entire sequence of relations. Since $q$ holds at $r$ and fails at all its successors,
\[
  q\lor\varphi\in K_i^n(r)
     \quad\Longleftrightarrow\quad A^n,r\models\Box_i\varphi .
\]
Hence (4) fails. Finally, $r$ has an $i$-successor at every finite stage, but each arrow to $v_m$ disappears at step $m+1$. Thus $R_i^\omega(r)=\varnothing$, refuting (11).

To compare (7) and (9), put $S_n=R_i^n(w)$. The members of $S_n$ satisfying $\varphi$ at stage $n$ are precisely those in $S_{n+1}$. Hence
\[
  \varphi\in W_i^n(w)\setminus B_i^n(w)
  \quad\Longleftrightarrow\quad S_n\ne\varnothing\ \text{and}\ S_{n+1}=\varnothing .
\]
Since $B_i^n(w)\subseteq W_i^n(w)$ and the $S_n$ decrease, the two membership tests differ at most once. Thus (7) and (9) are equivalent. Taking complements gives $(9)\Leftrightarrow(10)$ and $(5)\Leftrightarrow(6)$. Finally, (5) implies (9) by testing membership of $\varphi$. Together, these implications show that (1)--(12) are equivalent to (U).

Condition (4) implies (13) by taking the membership test for $\varphi$. To see that the converse fails, announce $\varphi=\Diamond_i\Box_i\bot$. Wherever $\varphi$ is true, it has an $i$-successor with no $i$-successors of its own, at which $\varphi$ is false. Hence $\varphi$ never belongs to $K_i^n(w)$, and (13) holds on all models. On the initial model with $W=\omega$, $xR_i y$ iff $y<x$, and all other relations empty, induction gives
\[
   xR_i^n y\quad\Longleftrightarrow\quad n\le y<x .
\]
Indeed, at stage $n$ the states satisfying $\varphi$ are exactly those above $n$. Each sees the dead end $n$, whereas states at or below $n$ have no $i$-successor. The next update therefore removes precisely the remaining arrows to $n$. This model changes at every finite step, so (U) fails.

For the assertion about $\varphi\in D_i^n(w)$, the BPAL update rule gives $\varphi\in D_i^n(w)$ iff $R_i^{n+1}(w)\ne\varnothing$. These successor sets are decreasing, so their nonemptiness can change truth value at most once.

The transfinite versions of (1)--(10) and (13) are trivial by Lemma~\ref{lem:iteration-properties}(\ref{item:iteration-fixed}).
\end{proof}

In short, for fixed $\varphi$ and $i$, conditions (1)--(6) on the stabilization of truth, belief, possibility, knowledge, knowing whether, and ignorance are all equivalent when required to hold at every pointed model. Those are further equivalent to (7)~the stabilization of whether the agent believes the announcement formula $\varphi$ and (8)~whether to consider $\lnot\varphi$ possible. The same holds for (9)~knowing whether and (10)~ignorance. These conditions further imply (13)~the stabilization of whether the agent knows \(\varphi\). The converse, however, does not hold because an agent may consistently fail to know \(\varphi\) for alternating reasons. The agent may alternate indefinitely between failing to believe \(\varphi\) when it is true and believing it when it is false. Such oscillations in belief may also give rise to oscillations in knowledge of other formulas. 

Perhaps more surprisingly, these stabilization conditions are also equivalent to (11)~the preservation of consistency of belief at the limit stage \(\omega\). The underlying intuition is that arbitrarily late deletions of arrows can be exploited both to generate indefinite oscillations in belief and to construct a model in which every finite stage leaves some possibilities open, yet none survives to the limit.

Finally, the truth value of $\Diamond_i\varphi$ at $w$ always stabilizes. Indeed, if $\Diamond_i\varphi$ is false at $w$ at some finite stage, the next announcement leaves $w$ with no $i$-successors, and hence $\Diamond_i\varphi$ remains false thereafter. Otherwise, at every finite stage, $w$ has at least one $i$-successor satisfying $\varphi$, so $\Diamond_i\varphi$ remains true throughout the finite stages.

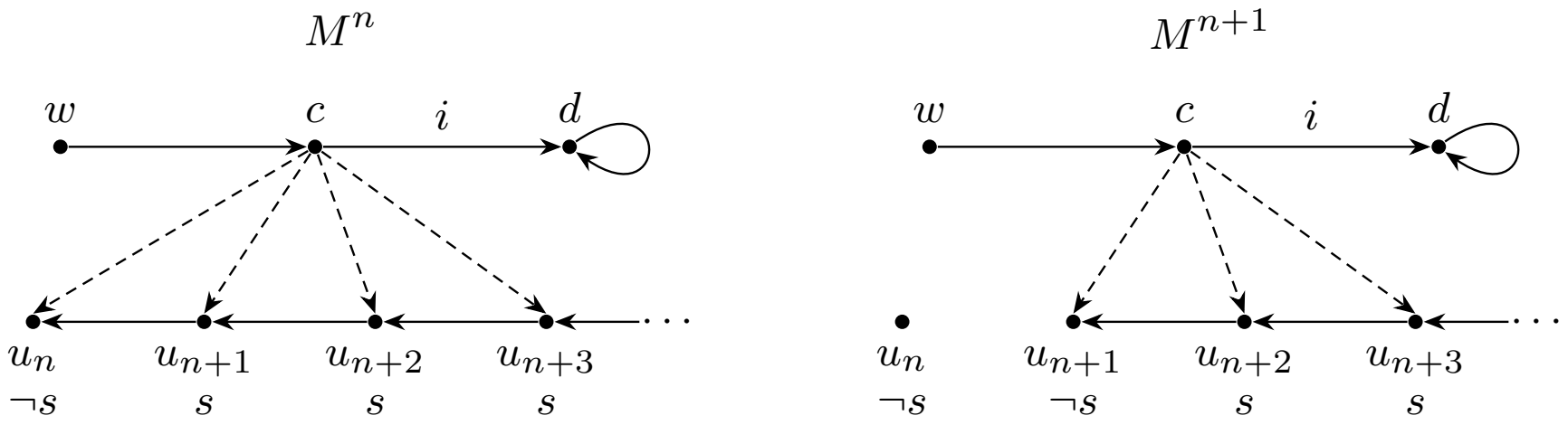
\begin{figure}[H]
  \centering
  \begin{tikzpicture}[
    x=1cm,y=1cm,font=\small,
    state/.style={circle,fill=black,inner sep=0pt,minimum size=3pt},
    access/.style={-{Stealth[length=4.5pt,width=3.5pt]},line width=0.45pt},
    conditional/.style={access,dash pattern=on 2.4pt off 1.6pt}
  ]
    % Keep the chain aligned across panels as u_n becomes isolated.
    \foreach \stage/\shift/\exponent in {0/0/n,1/6.35/{n+1}} {
      \begin{scope}[xshift=\shift cm]
        \node at (2.25,2.14) {$M^{\exponent}$};
        \node[state,label=above:$w$] (w) at (0.20,1.28) {};
        \node[state,label=above:$c$] (c) at (2.06,1.28) {};
        \node[state,label=above:$d$] (d) at (3.92,1.28) {};
        \draw[access] (w) -- (c);
        \draw[access] (c) -- node[above] {$i$} (d);
        \draw[access] (d.40) .. controls +(0.7,0.48) and +(0.7,-0.48) .. (d.-40);

        \foreach \index [count=\offset from 0] in {n,n+1,n+2,n+3} {
          \node[state,label=below:$u_{\index}$] (u\offset) at ({1.25*\offset},0) {};
          \ifnum\offset<\stage\relax\else
            \draw[conditional] (c) -- (u\offset.north);
          \fi
          \ifnum\offset>\stage\relax
            \pgfmathtruncatemacro{\previous}{\offset-1}
            \draw[access] (u\offset) -- (u\previous);
            \node at ({1.25*\offset},-0.61) {$s$};
          \else
            \node at ({1.25*\offset},-0.61) {$\neg s$};
          \fi
        }
        \draw[access] (4.43,0) -- (u3);
        \node[inner sep=0pt] at (4.66,0) {$\cdots$};
      \end{scope}
    }
    \node[below=3pt] at (current bounding box.south)
      {In $M^r$, a dashed arrow $c\to u_h$ is present exactly when $h\ge r$ and $a_h=0$.};
  \end{tikzpicture}
  \caption{The update in Theorem~\ref{thm:belief-set-dynamics}(\ref{item:prescribed-sequence}). For (\ref{item:prescribed-announcement}), omit $w$ and the arrow $w\to c$ from both panels.}
  \label{fig:prescribed-sequence}
  \parbox{\linewidth}{\figurecaptionfont\raggedright\textbf{Alt text:} The path from w through c to d and the loop at d persist. A dashed arrow from c to a state on the remaining chain is present exactly when the corresponding sequence entry is zero. The update isolates the left endpoint, and s becomes false at the next state.}
\end{figure}

We conclude the paper by stating several properties of belief, possibility, and knowledge under iterated announcements of $\varphi$. Theorem~\ref{thm:belief-set-dynamics}(\ref{item:prescribed-announcement}) extends the result of \citet[Proposition~7]{agotnesVanDitmarschWang2018} by requiring knowledge and belief to follow the same sequence as the truth value of the announced formula. Part~(\ref{item:prescribed-sequence}) uses a separate observation formula to include possibility as well.
\begin{theorem}\label{thm:belief-set-dynamics}
  Fix $i\in G$. In (1)--(3), let $M=(W,\{R_i\}_{i\in G},V)$ be a model, $w\in W$, and $\varphi$ be the announcement formula.
  \begin{enumerate}
    \item For all $n,m<\omega$, $B_i^n(w)\subseteq B_i^m(w)\iff D_i^m(w)\subseteq D_i^n(w)$.
    \item\label{item:belief-monotonicity} For all $n<\omega$ and $X\in\{B,D\}$,
      \[
        \begin{aligned}
          X_i^n(w)\subseteq X_i^{n+1}(w)
            &\;\Longrightarrow\; X_i^n(w)\subseteq X_i^{n+1}(w)\subseteq X_i^{n+2}(w)\subseteq\cdots,\\
          X_i^n(w)\supseteq X_i^{n+1}(w)
            &\;\Longrightarrow\; X_i^n(w)\supseteq X_i^{n+1}(w)\supseteq X_i^{n+2}(w)\supseteq\cdots.
        \end{aligned}
      \]
Furthermore, in any class of frames contained in K45: for all $n<\omega$ and $X\in \{B, D\}$,
      \[
        \begin{aligned}
          &X_i^n(w)\subseteq X_i^{n+1}(w)
            \;\lor\; X_i^n(w)\supseteq X_i^{n+1}(w)\\
          &\qquad\Longrightarrow\quad
            X_i^{n+1}(w)=X_i^{n+2}(w)=X_i^{n+3}(w)=\cdots.
        \end{aligned}
      \]

\item\label{item:knowledge-monotonicity} For all $n<\omega$,
      \[
        \begin{aligned}
          &K_i^n(w)\subseteq K_i^{n+1}(w)
            \;\land\; \forall m\geq n+1,\; \varphi\in T^m(w)\\
          &\qquad\Longrightarrow\quad
            K_i^n(w)\subseteq K_i^{n+1}(w)\subseteq K_i^{n+2}(w)\subseteq\cdots,\\[.5ex]
          &K_i^n(w)\supseteq K_i^{n+1}(w)
            \;\land\; \forall m\geq n,\; \varphi\in T^m(w)\\
          &\qquad\Longrightarrow\quad
            K_i^n(w)\supseteq K_i^{n+1}(w)\supseteq K_i^{n+2}(w)\supseteq\cdots.
        \end{aligned}
      \]
Furthermore, in any class of frames contained in K45: for all $n<\omega$, if $R_i(w)$ is~finite,~then
      \[
        \begin{aligned}
          &K_i^n(w)\subseteq K_i^{n+1}(w)
            \;\lor\; K_i^n(w)\supseteq K_i^{n+1}(w)\\
          &\qquad\Longrightarrow\quad
            K_i^{n+1}(w)=K_i^{n+2}(w)=K_i^{n+3}(w)=\cdots.
        \end{aligned}
      \]
\item\label{item:prescribed-sequence} There are formulas $\varphi,\psi\in\mathcal{L}$ such that for all $(a_n)_{n<\omega}\in \{0,1\}^\omega$, there is a pointed model $(M,w)$, satisfying for all $n<\omega$,
\[
a_n=1\iff \psi\in K_i^n(w) \iff \psi\in B_i^n(w)\iff \psi\in D_i^n(w)\iff \psi\in T^n(w).
\] 
\item\label{item:prescribed-announcement} There is a formula $\varphi\in\mathcal{L}$ such that for all $(a_n)_{n<\omega}\in \{0,1\}^\omega$, there is a pointed model $(M,w)$, satisfying for all $n<\omega$,
\[
a_n=1\iff \varphi\in K_i^n(w) \iff \varphi\in B_i^n(w)\iff \varphi\in T^n(w).
\]
\end{enumerate}
\end{theorem}
\begin{proof}
For (1)--(3), write $S_r=R_i^r(w)$, $B_r=B_i^r(w)$, $K_r=K_i^r(w)$, and $T_r=T^r(w)$.

(1) For every $\chi$, we have $\chi\in D_i^r(w)$ iff $\neg\chi\notin B_r$, and $\chi\in B_r$ iff $\neg\chi\notin D_i^r(w)$. These two equivalences give the stated reversal of inclusion.

(2) Let $t_\varphi$ be the reduction from the proof of Lemma~\ref{lem:iteration-properties}(\ref{item:iteration-logical}). Define
\[
  F(A)=\{\chi\in\mathcal L:(\varphi\to t_\varphi(\chi))\in A\}
  \qquad(A\subseteq\mathcal L).
\]
Since $S_{r+1}=\{v\in S_r:M^r,v\models\varphi\}$, we have $B_{r+1}=F(B_r)$. Monotonicity of $F$ propagates either inclusion for $B_i$, and (1) gives the result for $D_i$.

On an initial K45 frame, transitivity and Euclideanness give $R_i(v)=R_i(w)$ for every $v\in R_i(w)$. Each update restricts all arrows to the same set of targets, so $R_i^r(v)=S_r$ for every $v\in S_r$. Hence $w$ and all its $i$-successors agree on every $\Box_i\chi$ at stage $r$. In particular, exactly one of $\Box_i\chi$ and $\neg\Box_i\chi$ belongs to $K_r$, and the same holds for $B_r$ whenever $S_r\ne\varnothing$.

If $S_{n+1}=\varnothing$, then $B_r=\mathcal L$ for all $r\ge n+1$. Otherwise, if $B_n$ and $B_{n+1}$ are comparable, they contain the same member of each pair, so every $\Box_i\chi$ has the same truth value at $w$ at both stages. Thus $B_n=B_{n+1}$. Equality persists under $F$ and transfers to $D_i$ by (1).

(3) Since $K_r=B_r\cap T_r$, we have $F(K_r)=B_{r+1}\cap F(T_r)$. By reduction, $F(T_r)=T_{r+1}$ if $\varphi\in T_r$, and $F(T_r)=\mathcal L$ otherwise. Hence
\[
  F(K_r)=
  \begin{cases}
    K_{r+1} & \text{if }\varphi\in T_r,\\
    B_{r+1} & \text{if }\varphi\notin T_r.
  \end{cases}
\]
Monotonicity of $F$ now gives
\[
  \begin{aligned}
    K_r\subseteq K_{r+1},\ \varphi\in T_{r+1}
      &\implies K_{r+1}\subseteq F(K_r)\subseteq F(K_{r+1})=K_{r+2},\\
    K_r\supseteq K_{r+1},\ \varphi\in T_r
      &\implies K_{r+1}=F(K_r)\supseteq F(K_{r+1})\supseteq K_{r+2}.
  \end{aligned}
\]
Induction from $r=n$ gives the two chains.

Now suppose that the initial frame is K45, $S_0$ is finite, and $K_n$ and $K_{n+1}$ are comparable.
We first show that the belief sets are constant from stage $n$ onward.
By the argument in (2), $K_r$ contains exactly one of $\Box_i\chi$ and $\neg\Box_i\chi$ for each $\chi$. It contains $\Box_i\chi$ precisely when $\chi\in B_r$.
If $B_n$ and $B_{n+1}$ differed on some $\chi$, then $K_n$ and $K_{n+1}$ would contain opposite members of this pair and would be incomparable.
Thus $B_n=B_{n+1}$. Write $B$ for this common set. Since $B_{n+1}=F(B_n)$, we have $F(B)=B$ and hence $B_r=B$ for all $r\ge n$.

Finiteness of $S_0$ now gives $\varphi\in B$. Indeed, the decreasing sequence of finite sets $S_r$ satisfies $S_q=S_{q+1}$ for some $q\ge n$.
Thus every $i$-successor of $w$ at stage $q$ satisfies $\varphi$ at that stage, so $\varphi\in B_q=B$.

We next show that for any $t\ge n$,
\[
  K_t=B \quad\Longrightarrow\quad K_r=B\quad\text{for all }r\ge t.
\]
Assume $K_t=B$ and proceed by induction on $r$, starting at $r=t$.
For the induction step, suppose that $K_r=B$. Since $\varphi\in B$, we have $\varphi\in K_r\subseteq T_r$.
Thus the announcement is true at $w$ at stage $r$, so the first case in the formula for $F(K_r)$ applies. We obtain
\[
  \begin{aligned}
    K_{r+1} &= F(K_r) && \text{since }\varphi\in T_r\\
            &= F(B)   && \text{by the induction hypothesis}\\
            &= B      && \text{since }F(B_n)=B_{n+1}=B.
  \end{aligned}
\]
This completes the induction.

If $T_n=T_{n+1}$, Lemma~\ref{lem:iteration-properties}(\ref{item:iteration-logical}) gives $T_r=T_n$ for all $r\ge n$. Hence $K_r=B\cap T_n=K_n$ for all such $r$.

Suppose now that $T_n\ne T_{n+1}$. We show that $K_t=B$ for some $t\in\{n,n+1\}$.
By comparability, choose $s,t$ with $\{s,t\}=\{n,n+1\}$ and $K_s\subseteq K_t$.
Since $T_s$ and $T_t$ are distinct complete theories, choose $\eta\in T_s\setminus T_t$.
Let $\chi\in B$ be arbitrary. Since $\chi\in B_s$, every $i$-successor of $w$ at stage $s$ satisfies $\chi\lor\eta$. At $w$ itself, $\chi\lor\eta$ holds because $\eta\in T_s$.
Thus $\chi\lor\eta\in K_s\subseteq K_t\subseteq T_t$. As $\eta\notin T_t$, it follows that $\chi\in T_t$.
Consequently, $B\subseteq T_t$, so $K_t=B\cap T_t=B$.
The induction gives $K_r=B$ for all $r\ge t$. Since $t$ is either $n$ or $n+1$, this gives $K_{n+1}=K_{n+2}=\cdots=B$.

(4) Put $s=\Diamond_i\top$ and $b=\Box_i s$.
For a prescribed sequence $(a_h)_{h<\omega}$, take states $w,c,d$ and $u_h$ ($h<\omega$), with $p$ true just at $w$. The only arrows are
\[
  wR_i c,\quad cR_i d,\quad dR_i d,\quad
  u_{h+1}R_i u_h\ (h<\omega),\quad cR_i u_h\ (a_h=0).
\]
Announce $\varphi=s$. Figure~\ref{fig:prescribed-sequence} shows the update from $M^n$ to $M^{n+1}$.
The loop at $d$ keeps $s$ true there, so $cR_i d$ persists. Thus $s$ stays true at $c$, and $wR_i c$ persists as well.
The chain initially ends at $u_0$. Each update deletes the arrows into its current endpoint, so at stage $n$ the chain ends at $u_n$ and all $u_h$ with $h<n$ are isolated.
The chain successors of $c$ at that stage are exactly the $u_h$ with $h\ge n$ and $a_h=0$.
At $u_n$ the formula $s$ is false, while at $d$ and every $u_h$ with $h>n$ it is true.
Hence $M^n,c\models b$ iff the arrow from $c$ to $u_n$ is absent, that is, iff $a_n=1$.

Take the observation formula
\[
  \psi=(p\land\Box_i b)\lor(\neg p\land b).
\]
At each stage $\psi$ at $c$ has the truth value of $b$ at $c$, and $\psi$ at $w$ has that same value because $c$ is its only successor. This gives all four membership equivalences, including possibility.

(5) Remove $w$ from the model in (4). Make $p$ true just at $c$, evaluate at $c$, and announce
\[
  \varphi=(p\land b)\lor(\neg p\land s).
\]
Every remaining arrow points to $d$ or to some $u_h$, where $p$ is false and $\varphi$ agrees with $s$.
Thus Figure~\ref{fig:prescribed-sequence} also shows the update in (5) once $w$ and its arrow to $c$ are omitted.
At $c$, both $\varphi$ and $\Box_i\varphi$ have the truth value of $b=\Box_i s$. By (4), they hold at stage $n$ iff $a_n=1$. This gives the claimed equivalence for truth, belief, and true belief.
\end{proof}

Theorem~\ref{thm:belief-set-dynamics}(2) states that if an agent acquires a new belief (possibility) without losing any older belief (possibility) at some stage, the agent's belief set (possibility set) grows monotonically under inclusion from that stage on. Similarly, if an agent loses a belief (possibility) without obtaining a new one at some stage, the agent's belief set (possibility set) shrinks monotonically under inclusion from that stage on. Under positive and negative introspection, if the change occurs from stage $n$ to stage $n+1$, the corresponding set remains constant at all finite stages from $n+1$ onward. For knowledge in general, we need $\forall m\geq n+1,\ \varphi\in T^m(w)$ in the increasing case and $\forall m\geq n,\ \varphi\in T^m(w)$ in the decreasing case. However, under some conditions that are often satisfied in many scenarios (i.e., if agents satisfy positive and negative introspection and consider finitely many states possible), whenever an agent acquires new knowledge without losing previously acquired knowledge or he loses some knowledge without acquiring any new knowledge at some stage, his knowledge stabilizes from that stage on.

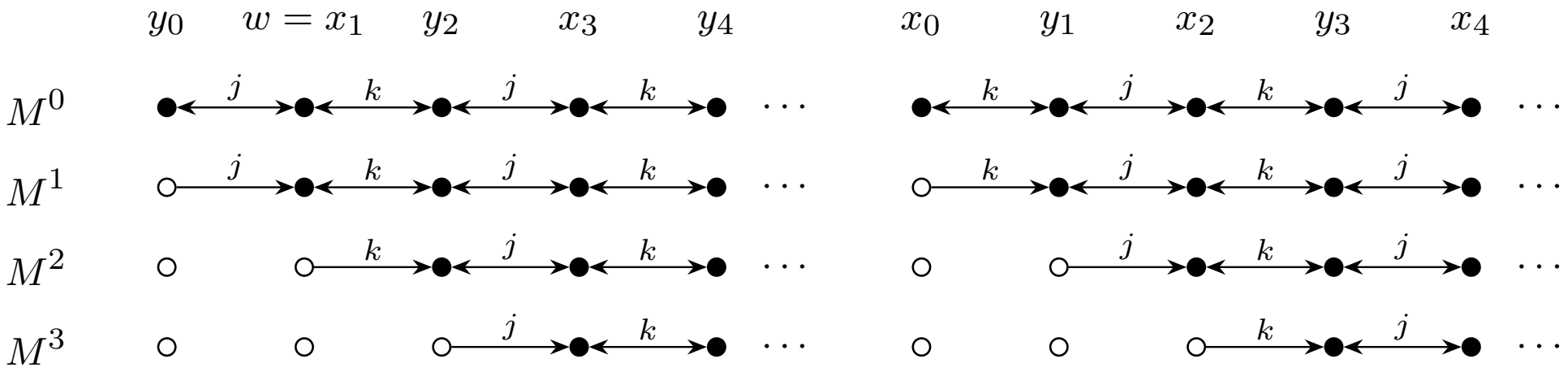
\begin{figure}[H]
  \centering
  \begin{tikzpicture}[
    x=1.12cm,y=0.65cm,font=\small,inner sep=0pt,
    state/.style={circle,draw,minimum size=4pt,line width=0.5pt},
    access/.style={line width=0.45pt,>={Stealth[length=4.5pt,width=3.5pt]}},
    agent/.style={above=1.5pt,font=\footnotesize}
  ]
    \foreach \stage in {0,...,3}
      \node at (-0.95,-\stage) {$M^{\stage}$};

    % The two chains alternate the roles of x and y and of j and k.
    \foreach \shift/\states/\leftAgent/\rightAgent in {
      0/{y_0,w=x_1,y_2,x_3,y_4}/j/k,
      6.15/{x_0,y_1,x_2,y_3,x_4}/k/j} {
      \begin{scope}[xshift=\shift cm]
        \foreach \state [count=\index from 0] in \states
          \node at (\index,1.05) {$\state$};
        \foreach \stage in {0,...,3} {
          \foreach \index in {0,...,4} {
            \ifnum\index<\stage\relax
              \node[state] (v\index) at (\index,-\stage) {};
            \else
              \node[state,fill=black] (v\index) at (\index,-\stage) {};
            \fi
          }
          \node at (4.52,-\stage) {$\cdots$};
          % At the boundary only the arrow into W_r survives.
          \foreach \from/\toIndex/\labelAgent in {0/1/\leftAgent,1/2/\rightAgent,2/3/\leftAgent,3/4/\rightAgent} {
            \ifnum\toIndex=\stage\relax
              \draw[access,->] (v\from) -- node[agent] {$\labelAgent$} (v\toIndex);
            \fi
            \ifnum\toIndex>\stage\relax
              \draw[access,<->] (v\from) -- node[agent] {$\labelAgent$} (v\toIndex);
            \fi
          }
        }
      \end{scope}
    }
    \node[below=6pt] at (current bounding box.south)
      {Every state has $i$-successor set $W_r$ (filled dots). Only these states have $j$- and $k$-loops.};
  \end{tikzpicture}
  \caption{The model in Remark~\ref{rem:knowledge-and-possibility} at stages $0$ to $3$.}
  \label{fig:knowledge-and-possibility}
  \parbox{\linewidth}{\figurecaptionfont\raggedright\textbf{Alt text:} Links for agents j and k alternate along two chains. Filled dots are the i-successors of every state and have loops for both j and k. Each update removes all arrows into the leftmost filled dot in each chain. State w loses its last j-successor at stage two and its last k-successor at stage three.}
\end{figure}

From (4), it follows, for example, that there is a situation in which knowledge, belief, possibility, and truth oscillate forever as in $(a_n)_n=(1,0,1,0,\cdots)$. By (5), there is a formula $\varphi$ and a situation in which an agent knows $\varphi$ but it becomes false and he no longer believes it after the announcement of the previously known formula $\varphi$  (take $a_0=1, \,a_1=0$).  
\begin{remark}[Knowledge and possibility under iterated announcements]\label{rem:knowledge-and-possibility}
Both monotonicity implications in Theorem~\ref{thm:belief-set-dynamics}(\ref{item:belief-monotonicity}) fail for $K_i$, even on an initial S5 frame.
The same example shows that the finiteness assumption in the K45 part of Theorem~\ref{thm:belief-set-dynamics}(\ref{item:knowledge-monotonicity}) cannot be dropped.

Take $G=\{i,j,k\}$ and $W=\{x_h,y_h:h<\omega\}$. Let $p$ be true exactly at the $x_h$ and all other letters be false everywhere. Let $R_i$ be universal and $R_j,R_k$ be equivalence relations with nonsingleton classes $\{x_{h+1},y_h\}$ and $\{y_{h+1},x_h\}$, respectively, for $h<\omega$. Announce
\[
  \varphi=(p\land\Diamond_j\neg p)\lor(\neg p\land\Diamond_k p).
\]
At stage $r$ the original arrows are restricted to targets in $W_r=\{x_h,y_h:h\ge r\}$. This holds at $r=0$. If it holds at $r$, then for $h\ge r$ the states $x_h$ and $y_h$ satisfy $\varphi$ iff $h>r$. Indeed, they respectively require $y_{h-1}$ and $x_{h-1}$ as successors, and neither exists for $h=0$. Thus the next set of targets is $W_{r+1}$. The submodel on $W_r$ is closed under successors and isomorphic to $M$ by subtracting $r$ from the indices. Thus $B_i^r(w)$ is the same at every stage, since $R_i^r(w)=W_r$.

Take $w=x_1$ as in Figure~\ref{fig:knowledge-and-possibility}. At stages \(0\) and \(1\), \(w\) is its own \(i\)-successor, so \(B_i^r(w)\subseteq T^r(w)\) and hence \(K_i^r(w)=B_i^r(w)\) for \(r=0,1\). Since the belief sets are constant, we obtain \(K_i^0(w)=K_i^1(w)\). Write $\delta_\ell=\Diamond_\ell\top$ for $\ell=j,k$. Both formulas hold throughout $W_r$ at stage $r$, whereas $w$ loses its last $j$-successor at stage $2$ and its last $k$-successor at stage $3$. Hence
\[
  \begin{aligned}
    \delta_j &\in K_i^1(w)\setminus K_i^2(w),\\
    \delta_k &\in K_i^2(w)\setminus K_i^3(w),\\
    (\delta_k\to\delta_j) &\in K_i^3(w)\setminus K_i^2(w).
  \end{aligned}
\]
Since $K_i^2(w)
=B_i^2(w)\cap T^2(w)
\subseteq B_i^2(w)
=B_i^1(w)
=K_i^1(w)$, we have $K_i^1(w)\supsetneq K_i^2(w)$, and $K_i^2(w)$ and $K_i^3(w)$ are incomparable.

Finally, the possibility clause in Theorem~\ref{thm:belief-set-dynamics}(\ref{item:prescribed-sequence}) cannot be carried over to Theorem~\ref{thm:belief-set-dynamics}(\ref{item:prescribed-announcement}).
If $\varphi\notin D_i^n(w)$, then $R_i^{n+1}(w)=\varnothing$. For every $m>n$ we then have $D_i^m(w)=\varnothing$ and $B_i^m(w)=\mathcal L$. In particular, once $\varphi$ ceases to be possible, it can never become possible again.
\end{remark}

\section{Concluding remarks}\label{sec:concluding-remarks}
In this paper, we asked what it means to publicly announce the same information repeatedly to a group of agents in terms of stabilization and convergence of models, pointed models, and truth, as well as knowledge, belief, possibility, knowing whether and ignorance. The various notions of stabilization and convergence introduced here are expected to lead to a more general theory of updates in modal logics such as private announcements or any epistemic actions in dynamic epistemic logic, or even dynamic logic and temporal logic.

Remark~\ref{rem:logical-convergence-without-stabilization} shows that there is a situation in which every time $\varphi$ is truthfully announced, the agents obtain new knowledge (in fact, $A^n,w\models\varphi$ and $\lnot p_n\in K_i^{n+1}(w)\backslash K_i^n(w)$ for all $n<\omega$ in Remark~\ref{rem:logical-convergence-without-stabilization}). This means that iterated announcements of $\varphi$ can bring about new information forever that can be distinguished by formulas. Also, repetition may be epistemically significant even when the addressee already knows what is being announced and can correctly anticipate its consequences at every finite stage. In fact, for each $n<\omega$, let $\chi_n:=[\uparrow \varphi]^n\psi$ be the formula which says that $\psi$ is true at stage $n$ in the proof of Theorem~\ref{thm:belief-set-dynamics}(4) and let $K_i\chi_n:=\chi_n\land\Box_i\chi_n$. Then, one can check that $M,w\models K_i\chi_n\lor K_i\lnot\chi_n$ holds for each $n<\omega$, so that agent $i$ knows the truth value of $\psi$ at stage $n$ from the outset even though his knowledge keeps changing under iterated announcements.

Furthermore, Theorem~\ref{thm:stabilization-convergence-pointed} $(3)\not\Rightarrow (5)$ shows that there is a situation in which knowledge and belief stabilize while the model keeps changing. This means that iterated announcements of $\varphi$ can convey information that cannot be captured by the object language (the multi-agent epistemic logic) available to the analyst. If the language used by agents was limited to the object language, this would mean that iterated announcements of $\varphi$ could contain information that agents cannot distinguish. Of course, epistemic logic does not necessarily model agents' internal reasoning and there is room for discussion as to which language should be assumed to be used by agents (e.g., first-order logic, natural languages) or whether they need a language for reasoning at all.     

On the other hand, by quantifying over all models and formulas, finite stabilization of information captured by models agrees with that of truth, knowledge, and belief (Theorems~\ref{thm:truth-stabilization-formulas},\ref{thm:stabilization-turh-belief-possibility}). When these equivalent conditions hold, we could say that the amount of information that $\varphi$ has is finitary in a certain sense. We leave for future work the question of how to quantify the information content of a formula.

Also, the Kripke models used here broadly capture the phenomena described in (viii) of Section~\ref{sec:introduction} while leaving those described in (i)--(vii) largely unmodeled. In that sense, not only formulas but also models do not fully capture the information that iterated announcements of $\varphi$ have (e.g., ``$\varphi$ has been announced exactly 100 times at this stage'').

Much remains to be said about the gain and loss of knowledge, belief, and possibility in Theorem~\ref{thm:belief-set-dynamics}(2)(3) in terms of belief revision theory, which we leave for future work. Another direction for future research is to determine under what conditions the outcome of transfinitely iterated announcements can be realized through finitely many announcements. Adding the common knowledge operator and analyzing frame classes other than K also remain open problems. For the latter, some of our results might fail especially in single-agent K45 (i.e., when the agent has access to his own beliefs and does not have to take others' beliefs into consideration). 
\backmatter

\section*{Funding}
This research was supported by the Science Tokyo Support Program for Doctoral Students, funded by the Universities for International Research Excellence.

\section*{Acknowledgements}
I thank Koki Okura for his helpful comments during seminars. The author used GPT-6.2 Astra and GPT-6.3 Astra for reasoning, literature search, coding, drawing figures, and proofreading. This paper is the result of hundreds of iterative discussions with these models and the manuscript was thoroughly checked by the author, who takes full responsibility for the final content.

\bibliography{references}
\end{document}